\documentclass[a4paper,UKenglish,cleveref, autoref, thm-restate,nolineno]{socg-lipics-v2021}

\usepackage{bm}
\usepackage{graphicx}
\usepackage{subcaption}
\usepackage{lscape}

\newcommand{\homeo}{\Lambda}
\newcommand{\ddist}{d_F}
\newcommand{\standdist}{\hat{d}_F}

\newcommand{\fdist}{\tilde{d}_{F}}

\newcommand{\aone}{\kappa}
\newcommand{\atwo}{\sigma}
\newcommand{\bone}{\psi}
\newcommand{\btwo}{\phi}
\newcommand{\varOne}{\varphi}
\newcommand{\varTwo}{\eta}

\title{A New Integral Fr\'echet Distance for Curves} 

\titlerunning{A New Integral Fr\'echet Distance for Curves} 

\author{Chun Sen Liu}{Department of Mechanical Engineering, Pennsylvania State University, University Park, Pennsylvania, 16801, United States of America}{cpl5586@psu.edu}{https://orcid.org/0000-0002-5909-8458}{}

\author{David M. Williams}{Department of Mechanical Engineering and Department of Mathematics, Pennsylvania State University, University Park, Pennsylvania, 16801, United States of America}{david.m.williams@psu.edu}{https://orcid.org/0009-0009-9137-1416}{}

\Copyright{C. Liu and D. M. Williams} 

\authorrunning{C. Liu and D. M. Williams} 



\EventEditors{John Q. Open and Joan R. Access}
\EventNoEds{2}
\EventLongTitle{43rd International Symposium on Computational Geometry (SoCG 2027)}
\EventShortTitle{SoCG 2027}
\EventAcronym{SoCG}
\EventYear{2027}
\EventDate{June 21, 2027}
\EventLocation{Bengaluru, India}
\EventLogo{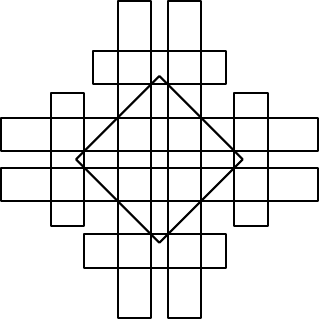}
\SeriesVolume{????}

\begin{document}

\maketitle


\begin{abstract}
The integral Fr\'echet distance is an important alternative to the standard pointwise Fr\'echet distance, as it provides an average measure of the distance between curves which is less sensitive to outliers. The purpose of the present paper is to introduce a new integral Fr\'echet distance, and compare this distance to the traditional integral Fr\'echet distance originally formulated by Brakatsoulas et al.~``On map-matching vehicle
tracking data,'' In the Proceedings of the 31st International Conference on Very Large Data Bases, (2005). In this work, we begin by analyzing the traditional integral Fr\'echet distance, and we prove for the first time, that it satisfies a \emph{hybrid} triangle inequality, under moderate assumptions on the trajectory traversal speeds. Furthermore, we construct a new integral Fr\'echet distance, and we prove it satisfies an \emph{additive-offset} triangle inequality. We prefer the new distance to the traditional distance, as the additive-offset triangle inequality is a stronger inequality than the hybrid inequality. We also note that the new integral distance fulfills all the remaining requirements of a metric. 
In addition to theoretical analysis, we rigorously evaluate the new integral Fr\'echet distance through a series of numerical experiments. These experiments demonstrate (for certain cases) the superior performance of the new integral distance, relative to the standard pointwise distance and the traditional integral distance. Furthermore, they demonstrate that the hybrid and additive-offset triangle inequalities are satisfied in practice. Based on these results, we contend that the new integral distance provides a robust and accurate tool for curve-similarity assessment.
\end{abstract}

\section{Introduction}
Measuring the geometric and topological similarity between different curves is a foundational problem that arises in fields such as handwriting analysis, computer-aided design (CAD), and protein structure alignment. For example, handwritten strokes are recorded as multi-dimensional time series~\cite{sriraghavendra2007frechet}, and this  presents a parametric alignment challenge because the exact same spatial geometry can be generated at different parametric speeds or recorded with irregular sampling frequencies~\cite{alt1995computing,sakoe1978dynamic}. Establishing true geometric similarity between handwritten letters requires distance formulations that evaluate the shape of the curve, independent of how the data was originally sampled. An analogous set of challenges affect CAD modeling. In this context, it is often necessary to compute so-called \emph{trimming} curves or $p$-curves~\cite{gammon2018review,park2021boundary}, which define the boundaries of CAD surfaces. When two CAD surfaces intersect, it is important for the trimming curves on both surfaces to be virtually identical, otherwise the resulting CAD model will contain seams or gaps~\cite{gammon2018review,taylor2018geometry}. Engineers need an accurate procedure for comparing trimming curves, as small differences between curves  can result in significant issues, such as invalid meshes, or mispredictions of physics. Finally, curve comparisons are also necessary for  structural biology and bioinformatics. A polygonal chain in $\mathbb{R}^3$ can be used to model the polypeptide backbone of a protein~\cite{aronov2006frechet,jiang2008protein}. To align and classify these configurations, a distance measure that evaluates spatial proximity while preserving sequential ordering is required~\cite{holm1996mapping}. 

Historically speaking, efforts to quantify curve similarity  have often relied on pointwise distance measures, most notably the Hausdorff and Fr\'echet distances. 
In what follows, we will give a brief overview of the Hausdorff and Fr\'echet distances, for the sake of completeness. 
The Hausdorff distance, named after Felix Hausdorff~\cite{hausdorff1914}, is designed to measure the distance between finite point sets. The Hausdorff distance between two curves represents the longest distance someone would have to travel from a point on one curve to reach the closest point on the second curve. Intuitively, it is the minimum radius a thick paintbrush must possess so that a stroke drawn along the entirety of one curve overlaps with the second. We note that the Hausdorff distance treats curves as unordered point sets, and therefore it remains invariant to reparameterization and fails to respect the sequential topology of curves. In contrast, the Fr\'echet distance, named after Maurice Fr\'echet~\cite{frechet1906quelques}, explicitly enforces sequential correspondence. The \emph{continuous} Fr\'echet distance between two curves is obtained by taking the minimum of the maximum distances between points on the curves, where the minimization occurs over monotonically increasing  parameterizations of the curves. Intuitively, it is  the minimum leash length required for a person walking on one curve and a dog walking on the second curve to traverse their respective paths along the curves from start to finish, without backtracking. For polygonal chains, Eiter and Mannila~\cite{eiter1994computing} introduced the \emph{discrete} Fr\'echet distance. Intuitively, this formulation is analogous to measuring the minimum tether length for two tethered frogs hopping from vertex to vertex along separate chains of lily pads, which represent polygonal curves. If the strict forward-motion constraint is relaxed, permitting either traveler to backtrack, the continuous or discrete Fr\'echet distances become the \emph{weak} continuous or discrete Fr\'echet distances---see the pioneering work of Alt and Godau~\cite{alt1995computing} for details. We note that the literature on the Fr\'echet distance is quite vast, and we refer the interested reader to~\cite{agarwal2014computing,aronov2006frechet,bringmann2014walking,bringmann2016approximability,buchin2017four,buchin2017computing,cheng2023curve,driemel2013jaywalking,driemel2016clustering,dumitrescu2004frechet,har2014frechet} and the references therein for an exhaustive discussion of this literature.




The primary strength of traditional pointwise distance measures, including the Hausdorff and Fr\'echet distances, is that they satisfy the mathematical requirements of a metric. The key requirement---which is often the most difficult to satisfy---is the triangle inequality. While the popular pointwise distance measures satisfy the triangle inequality, this is not necessarily true for more general distance measures, as we will see later on. 

The primary weakness of the traditional pointwise distance measures is that they effectively operate as \emph{outlier} detectors. For example, while the Fr\'echet distance can successfully distinguish between important differences in path geometry and (fictitious) differences introduced by parametric misalignments, it still fundamentally depends on the  absolute maximum pointwise distance between curves. Intuitively, this is the longest extent of the leash. In the dog-walking analogy, if a dog stays perfectly beside its owner for an entire mile but then briefly  runs away to chase a squirrel, the Fr\'echet distance is defined entirely by the instance in which it chases the squirrel, effectively ignoring a mile of perfect  alignment. In most practical  datasets, such outliers are inevitable. A single hand tremor on a digital tablet, localized overshoots or undershoots in the trimming curves between two CAD surfaces, or a single flexible loop on an otherwise identical protein backbone will artificially inflate the distance. Consequently,  pointwise distance measures frequently fail to capture  average or holistic  differences between curves. To address this limitation, subsequent techniques for quantifying curve similarity have attempted to aggregate distances across the entirety of the curves. The most notable examples in this regard include Dynamic Time Warping (DTW), the average Hausdorff distance, and the average/integral Fr\'echet distance. In what follows, we will present a brief overview of these average distances.

\emph{Discrete} DTW or simply DTW was originally discovered by Vintsyuk~\cite{vintsyuk1968speech}, and then popularized by Sakoe and Chiba~\cite{sakoe1978dynamic}. DTW quantifies the difference between two curves by \emph{warping} the curves  in order to better align their peaks, and then summing the  Euclidean distances between the points on both curves. We note that the curves are aligned such that the sum of the Euclidean distances is minimized. 
Based on these characteristics, DTW simultaneously addresses the challenges of parametric misalignment and outlier sensitivity. It has been extensively applied to curve comparison tasks, most notably in online handwriting recognition~\cite{bahlmann2004writer,hsu2014inertial}. Unfortunately, because the standard formulation of DTW is inherently discrete, its cumulative sum is highly sensitive to vertex density and distribution; for example, artificially duplicating vertices along the exact same curves scales the cost and incorrectly inflates the overall distance. Furthermore, DTW fundamentally fails to satisfy the triangle inequality. In particular, it  only satisfies a relaxed triangle inequality that scales with the curves' vertex complexity~\cite{lemire2009faster}. However, more recent DTW formulations like $k$-DTW, introduced by Krivovsija et al.~\cite{krivovsija2025improved}, attempt to address this issue by enforcing a relaxed triangle inequality that depends on the parameter $k$. Here, $k$ controls the summation, as the $k$-DTW sums over the $k$ largest pairwise Euclidean distances. 
In addition, there have been preliminary efforts to construct a \emph{continuous} DTW (i.e.~a CDTW) by M. Buchin, K. Buchin, and coworkers~\cite{brankovic2020k,buchin2026fundamentals,Buchin_Nusser_Wong_2025,buchin2007computability,klaren2020continuous}. In a natural fashion, CDTW  reformulates discrete DTW by replacing the conventional summation procedure with integration. Evidently, this version of DTW is better-suited for continuous, non-polygonal curves. However, it  fails to satisfy the standard or relaxed triangle inequalities.

The average Hausdorff distance---introduced by Gerstl, Schutze, and coworkers~\cite{gerstl2011finding,schutze2012using}---is a simple alternative to DTW. In this case, the difference between curves is obtained by computing the Euclidean distance between each point on one curve and the closest point on the second curve, and then calculating an average of these distances using a power mean parameterized by $p$. While this technique is effective for addressing outlier sensitivity, it fails to satisfy the triangle inequality. In order to address this problem, Vargas and Bogoya~\cite{vargas2018generalization} developed a two-parameter $(p,q)$-averaged Hausdorff distance. Here, $p$ and $q$ are the parameters which control a generalized version of the power mean. The resulting $(p,q)$-averaged Hausdorff distance satisfies the triangle inequality when $1 \le p, q < \infty$~\cite{vargas2018generalization}. Unfortunately, similar to discrete DTW, the $(p,q)$-averaged Hausdorff distance is best-suited for discrete data. In response to this issue, Bogoya et al.~\cite{bogoya2018p} developed a \emph{continuous} $(p,q)$-averaged Hausdorff distance. This distance replaces the summations in the generalized power mean with integrations. A detailed discussion of this distance and its predecessors can be found  in~\cite{bogoya2019averaged}.  Nevertheless, because the average Hausdorff distances inherently evaluate proximity based on point-to-set distances, they treat curves as unordered point sets. Consequently, they cannot distinguish between topologically distinct curves that share the same underlying point set.

The \emph{discrete} average Fr\'echet distance, formulated by Mascret et al.~and Buchin~\cite{buchin2007computability,mascret2006coastline}, can be computed by summing over the point-to-point distances between curves which are traversed by monotonically increasing trajectories. The mathematical properties of the average distance have not been seriously investigated in the literature, although it has been used for some practical applications~\cite{dickson2012unrestrained,mascret2006coastline,seyler2015path}. To the authors' knowledge, the discrete average Fr\'echet distance fails to satisfy the triangle inequality or a relaxed version thereof. Failure to satisfy the triangle inequality is supported by numerical experiments in~\cite{seyler2015path}. In addition, as discussed previously, the discrete nature of the distance has well-understood drawbacks.  Therefore, more attention has been devoted towards the \emph{continuous} integral Fr\'echet distance, which was originally proposed by Brakatsoulas et al.~\cite{brakatsoulas2005map}. In order to formulate the continuous integral Fr\'echet distance, one starts with the discrete average distance, and then the associated summation is replaced by an arc-length weighted integral. Returning to the dog-walking analogy, rather than finding the maximum leash length required during the walk, the integral Fr\'echet distance minimizes the total leash length accumulated over the combined distance traversed by both travelers. The computability of the distance was established by Maheshwari et al.~\cite{maheshwari2018approximating} via a polynomial-time approximation algorithm. Similar work was performed by de Berg and Cook~\cite{de2011go} for the direction-based integral Fr\'echet distance. As a result, the integral Fr\'echet distance has many desirable properties, including continuity, computability, lack of sensitivity to outliers, and robustness in the presence of parametric misalignment. Unfortunately, the key issue is that it fails to satisfy the standard or relaxed triangle inequality. This was shown for a weak version of the integral Fr\'echet distance by Buchin~\cite{buchin2007computability}. 
Interestingly enough, while this previous analysis appears to be correct, it \emph{is} possible to prove that the (non-weak) integral Fr\'echet distance satisfies a variant of the triangle inequality, under moderate assumptions on the allowable trajectories. The proof of this fact appears for the first time in the current paper.


The principal objective of this paper is twofold:
\begin{enumerate}
    \item to prove that the integral Fr\'echet distance of Brakatsoulas et al.~\cite{brakatsoulas2005map} satisfies a variant of the triangle inequality,\
    \item to introduce a new type of integral Fr\'echet distance which satisfies a stronger variant of the triangle inequality.
\end{enumerate}

The remainder of this paper is organized as follows. Section~\ref{sec:pointwise_distance} establishes the preliminary definitions and notation associated with the pointwise, discrete and continuous Fr\'echet distances. Section~\ref{sec:new_distance} introduces the standard integral Fr\'echet distance of Brakatsoulas et al., and our new formulation of the integral Fr\'echet distance. Thereafter, we prove that both distances satisfy variants of the triangle inequality. In Section~\ref{sec:numerical_results} and the Appendix (Section~\ref{sec:testing_new_integral_distance}), we present numerical experiments showcasing the advantageous properties of the new integral Fr\'echet distance. Finally, in Section~\ref{sec:conclusion}, we provide some concluding remarks.

\section{Fr\'echet Distance Preliminaries} \label{sec:pointwise_distance}

In this section, we introduce the precise mathematical definitions for the discrete Fr\'echet distance and the continuous Fr\'echet distance. Note that these definitions are formulated in the pointwise setting.

Let us consider ordered sequences of points 
\begin{align*}
P = \left\{p_1, p_2, \ldots, p_k, \ldots, p_n \right\}, \qquad Q = \left\{q_1, q_2, \ldots, q_k, \ldots, q_m\right\},
\end{align*}
where each point $p_k$ or $q_k$ resides in $\mathbb{R}^n$.
The discrete Fr\'echet distance between sequences $P$ and $Q$ is given by the following expression
\begin{align}
    d_F(P,Q) := \min_{L} \max_{k \in [1,K]} \left\| p_{i_k} - q_{j_k} \right\|,
    \label{discrete_frechet}
\end{align}
where $L$ is a \emph{coupling} defined such that
\begin{align*}
    \nonumber L := &\Big\{ (i_k,j_k) \, | \, (i_1,j_1) = (0,0), (i_K,j_K) = (n,m), \\[1.0ex] 
    &(i_{k+1},j_{k+1}) = (i_k+1, j_k) \; \text{or} \; (i_{k+1},j_{k+1}) = (i_k, j_k+1) \; \text{or} \; (i_{k+1},j_{k+1}) = (i_k+1, j_k+1)   \Big\}.
\end{align*}
%
Now, let us consider curves $f(t) \in \mathcal{F}$ and $g(t) \in \mathcal{F}$,  where $\mathcal{F}$ is the space of continuous curves which map $[0,1]$ to $\mathbb{R}^n$. The continuous Fr\'echet distance between curves $f$ and $g$ is given by 
\begin{align}
    d_F(f,g) := \inf_{\alpha,\beta \in \Gamma} \sup_{t\in [0,1]} \left\| f(\alpha(t)) - g(\beta(t)) \right\|,
\end{align}
where $\alpha(t)$ and $\beta(t)$ are non-decreasing continuous trajectories which map $[0,1]$ to $[0,1]$, and $\Gamma$ is the space of all trajectories which are homeomorphic to $\alpha(t)$ and $\beta(t)$.

The continuous and discrete Fr\'echet distances satisfy the mathematical requirements of a metric and are numerically well-behaved. 


\section{Integral Fr\'echet Distances} \label{sec:new_distance}

In this section, our objective is to formulate practically useful, integral Fr\'echet distances which satisfy certain mathematical and numerical requirements.

\subsection{Mathematical Requirements} \label{sec:math_requirements}
In order to fix ideas, let us consider curves $f(t) \in \mathcal{F}$, $g(t) \in \mathcal{F}$, and $h(t) \in \mathcal{F}$. We are interested in formulating an integral distance $d(\cdot, \cdot)$ that fulfills the following mathematical requirements of a metric:

\begin{itemize}
    \item $d(f,g) \geq 0 \qquad \qquad \qquad \qquad \qquad \qquad \qquad$   (non-negativity)
    \item $d(f,g) = d(g,f) \qquad \qquad \qquad  \qquad \qquad \qquad$  (symmetry)
    \item $d(f,g) = 0 \iff f \simeq g \qquad \qquad \qquad \qquad \quad$ (identity of indiscernibles)
    \item $d(f, h) \leq d(f, g) + d(g, h)  \qquad \qquad \qquad \qquad$ (triangle inequality).
\end{itemize}

The first two requirements are natural, and do not merit further investigation. However, we deem it necessary to provide a more detailed discussion of the \emph{identity of indiscernibles} and the \emph{triangle inequality}. The identity of indiscernibles is discussed in Section~\ref{sec:equiv_relate_appendix} of the Appendix, and the triangle inequality is discussed below.



\subsubsection{The Triangle Inequality}

The standard triangle inequality can be modified by introducing a constant $\mathcal{C} \geq 1$, such that 
\begin{align}
    d(f, h) \leq \mathcal{C}\left(d(f, g) + d(g, h)\right). \label{relaxed_tri}
\end{align}
The inequality above is called the \emph{relaxed triangle inequality}. In addition, one may introduce a function $\mathcal{E}(g) \geq 0$, such that
\begin{align}
    d(f, h) \leq d(f, g) + d(g, h) + \mathcal{E}(g). \label{additive_tri}
\end{align}
The inequality above is called the \emph{additive-offset triangle inequality}. Finally, one may introduce a \emph{hybrid triangle inequality}, which combines the key aspects of the relaxed and additive-offset triangle inequalities
\begin{align}
    d(f, h) \leq \mathcal{C}\left(d(f, g) + d(g, h)\right) + \mathcal{E}(g).
    \label{hybrid_tri}
\end{align}
In Eqs.~\eqref{relaxed_tri}--\eqref{hybrid_tri}, we have amplified the right hand side of the traditional triangle inequality in order to ensure that an upper bound on $d(f,h)$ still holds. This may seem like a significant concession. However, the relaxed, additive-offset, and hybrid triangle inequalities can still be useful in practice. In order to see this, we must briefly explain some of the practical motivations for the traditional triangle inequality.

The traditional triangle inequality can be used to significantly reduce the computational costs of comparisons between members of a set of curves. For example, suppose that we construct a set of $k$ distinct curves, and we desire to estimate the distances between any two curves in the set. The naive approach for evaluating the distances is to simply compute all $k(k-1)/2$ pairwise distances between curves in the set. Unfortunately, this approach becomes computationally intractable as $k$ becomes large, as the cost scales with $\mathcal{O}(k^2)$. A much more efficient approach involves identifying a single reference curve $g_0$ which belongs to the set of curves. Next, one may compute the $k-1$ distances between $g_0$ and all other members of the set. Thereafter, an upper bound for the distance between any two curves $f$ and $h$ in the set can be computed by the traditional triangle inequality
\begin{align}
    d(f,h) \leq d(f,g_0) + d(g_0,h). \label{tri_original}
\end{align}
In addition, a \emph{lower} bound for the distance between any two curves $f$ and $h$ in the set can be computed via the \emph{reverse} triangle inequality, which follows directly from  Eq.~\eqref{tri_original}
\begin{align}
    \left| d(f,g_0) - d(g_0,h) \right| \leq d(f,h).
\end{align}
In summary, the distance between any two curves in the set can be estimated with only $\mathcal{O}(k)$ distance computations, as we only require the distances between $g_0$ and all other curves in the set.

It turns out, we can employ a similar strategy using the relaxed, additive-offset, or hybrid triangle inequalities. Under these circumstances, the upper bounds on $d(f,h)$ are not as strict, but they can nevertheless be estimated as follows
\begin{align}
    d(f, h) \leq \mathcal{C}\left(d(f, g_0) + d(g_0, h)\right), \label{relaxed_tri_ref}
\end{align}
\begin{align}
    d(f, h) \leq d(f, g_0) + d(g_0, h) + \mathcal{E}(g_0), \label{additive_tri_ref}
\end{align}
and 
\begin{align}
    d(f, h) \leq \mathcal{C}\left(d(f, g_0) + d(g_0, h)\right) + \mathcal{E}(g_0). \label{hybrid_tri_ref}
\end{align}
Next, \emph{lower} bounds on $d(f,h)$ can be obtained by constructing \emph{reverse} versions of Eqs.~\eqref{relaxed_tri_ref}--\eqref{hybrid_tri_ref}. In particular, we obtain the following reverse inequalities
\begin{align}
    \left| d(f,g_0) - d(g_0,h) \right| - \left(\frac{\mathcal{C}-1}{\mathcal{C}}\right) d_{\max} \leq d(f,h),
\end{align}
\begin{align}
    \left| d(f,g_0) - d(g_0,h) \right| - \mathcal{E}_{\max} \leq d(f,h),
\end{align}
and
\begin{align}
    \left| d(f,g_0) - d(g_0,h) \right| - \left(\frac{\mathcal{C}-1}{\mathcal{C}} \right) d_{\max} -\frac{\mathcal{E}_{\max}}{\mathcal{C}} \leq d(f,h).
\end{align}
Here, we define $d_{\max}$ and $\mathcal{E}_{\max}$ as follows
\begin{align*}
    d_{\max} := \sup_{q} \left[ d(q,g_0) \right], \qquad
    \mathcal{E}_{\max} := \sup_{q} \left[ \mathcal{E}(q) \right], 
\end{align*}
where $q$ is a generic member of the set of $k$ curves.

In accordance with the discussion above, we will require that our formulations of the integral Fr\'echet distance satisfy a traditional, relaxed, additive-offset, or hybrid triangle inequality.


\subsection{Numerical Requirements}

We are interested in avoiding the following numerical pitfalls:

\begin{itemize}
    \item Developing metrics that are non-differentiable at some point in their domain (especially if this point is the origin). Many optimization methods depend on the differentiability of the objective function in order to identify suitable search directions based on first- or second-derivative information.
    \item Developing metrics that are unbounded below. Most optimization processes attempt to minimize a function. However, this endeavor cannot succeed if the function is not bounded below. We note that similar issues can arise if the function of interest has a large number of local minima. 
    \item Developing metrics that require integration over an \emph{indefinite} function (i.e. a function which assumes positive, negative, and zero values). Integration over strictly non-negative or non-positive functions is preferred, as the resulting numerical integration procedures are less susceptible to cancellation errors. 
\end{itemize}

\subsection{Distance Construction}

 A natural approach for constructing an integral Fr\'echet distance is to leverage the definition of the \emph{path integral}. Towards this end, let us consider a scalar-valued function $F: \mathbb{R}^m \longrightarrow \mathbb{R}$ and a vector-valued path $\Theta(t) : [0,1] \longrightarrow \mathbb{R}^m$, where in general $m\neq n$. The integral of $F$ along the path $\Theta$ is given by
\begin{align*}
    I(F) = \int_{0}^{1} F(\Theta(t)) \left| \dot{\Theta}(t) \right| \, dt. 
\end{align*}
Evidently, this path integral can be used to measure the distance between two curves. 

In accordance with the pointwise case, we consider two continuous curves $f$ and $g$, which are parameterized by monotonically increasing trajectories $\alpha(t)$ and $\beta(t)$ that map $[0,1]$ to $[0,1]$. We seek to measure the distance between
\begin{align*}
    f(\alpha(t)) \quad \text{and} \quad g(\beta(t)).
\end{align*}
We can accomplish this task by:

\begin{enumerate}
    \item Computing the path integral of the difference between the two curves (see Brakatsoulas et al.~\cite{brakatsoulas2005map}). In this case, we define a \emph{differencing} function
    \begin{align*}
        F = F(\alpha(t), \beta(t)) = \left\| f(\alpha(t)) - g(\beta(t)) \right\|.
    \end{align*}
    The associated path integral is given by
    \begin{align}
       \nonumber I(F) &= \int_{0}^{1} F(\alpha(t), \beta(t)) \left| \left(\dot{\alpha}(t), \dot{\beta}(t)\right) \right| \, dt \\[1.0ex]
       &= \int_{0}^{1} \left\| f(\alpha(t)) - g(\beta(t)) \right\| \sqrt{(\dot{\alpha}(t))^2 + (\dot{\beta}(t))^2} \, dt. \label{frechet_type_one_pre}
    \end{align}
    Here, $\sqrt{(\dot{\alpha}(t))^2 + (\dot{\beta}(t))^2}$ is directly related to the arc length of the trajectory pairing $(\alpha(t),\beta(t))$. More generally, if we construct a two-dimensional trajectory $(x(t),y(t))$, then the length of the resulting trajectory curve is given by
    \begin{align*}
        L = \int_{a}^{b} \sqrt{(\dot{x}(t))^2 + (\dot{y}(t))^2} \, dt,
    \end{align*}
    where $a \leq t \leq b$.
    With this in mind, we can use the path integral (Eq.~\eqref{frechet_type_one_pre}) to define the following integral Fr\'echet distance
    \begin{align}
            \standdist(f,g) := \inf_{\alpha,\beta \in \homeo} \int_{0}^{1} \left\| f(\alpha(t)) - g(\beta(t)) \right\| \sqrt{(\dot{\alpha}(t))^2 + (\dot{\beta}(t))^2} \, dt, \label{frechet_type_one}
    \end{align}
    where $\homeo$ is the space of \emph{speed-constrained}, monotonically increasing, continuous trajectories which are homeomorphic to $\alpha(t)$ and $\beta(t)$. We often define $\homeo$ as follows
    \begin{align}
         \homeo = \left\{ \alpha(t) \, | \, \alpha(t): [0,1] \rightarrow [0,1], \; M \leq \dot{\alpha}(t) \leq N \right\}, \label{homeo_def}
    \end{align}
    where $0 \leq M \leq N < \infty$ are user-specified lower and upper \emph{speed limits} for trajectory traversal. The idea of imposing speed limits on the Fr\'echet distance trajectories is not original to this work, as demonstrated by Maheshwari and coworkers~\cite{maheshwari2009computing,maheshwari2011frechet}. However, to the authors' knowledge, this paper is the first to apply speed limits to the integral Fr\'echet distance.
    
    \item Computing the difference between the path integrals of the two curves. In this case, we define two functions
    \begin{align*}
        F(\alpha(t)) = \left\| f(\alpha(t)) \right\|, \qquad G(\beta(t)) = \left\| g(\beta(t)) \right\|.
    \end{align*}
    The associated path integrals are given by
    \begin{align*}
        I(F) = \int_{0}^{1} \left\| f(\alpha(t)) \right\| \left| \dot{\alpha}(t) \right|  \, dt, \qquad  I(G) = \int_{0}^{1} \left\| g(\beta(t)) \right\| \left| \dot{\beta}(t) \right| \, dt.
    \end{align*}
    We are now interested in computing the absolute difference of the path integrals
    \begin{align}
        \nonumber \left| I(F) - I(G) \right| &= \left| \int_{0}^{1} \left\| f(\alpha(t)) \right\| \left| \dot{\alpha}(t) \right|  \, dt - \int_{0}^{1} \left\| g(\beta(t)) \right\| \left| \dot{\beta}(t) \right| \, dt \right| \\[1.0ex] 
       \nonumber  &= \left| \int_{0}^{1} \left( \left\| f(\alpha(t)) \right\| \left| \dot{\alpha}(t) \right|  - \left\| g(\beta(t)) \right\| \left| \dot{\beta}(t) \right| \right) dt \right| \\[1.0ex]
        &= \left| \int_{0}^{1} \left( \left\| f(\alpha(t)) \right\| \dot{\alpha}(t)   - \left\| g(\beta(t)) \right\|  \dot{\beta}(t)  \right) dt \right|, \label{frechet_type_two_pre}
    \end{align}
    where we have used the monotonicity of $\alpha(t)$ and $\beta(t)$ on the last line. 
    
    A careful investigation of Eq.~\eqref{frechet_type_two_pre} reveals two issues: i) the expression yields the same value---independent of the particular trajectories $\alpha(t)$ and $\beta(t) \in \Lambda$, and ii) the expression contains an absolute value function which may introduce numerical complications. 

    With regards to the first point, one may observe that the expression in Eq.~\eqref{frechet_type_two_pre} can be rewritten as follows
    \begin{align*}
        &\left| \int_{0}^{1} \left( \left\| f(\alpha(t)) \right\| \dot{\alpha}(t)   - \left\| g(\beta(t)) \right\|  \dot{\beta}(t)  \right) dt \right| \\[1.0ex]
        &=\left|\int_{0}^{1} \left\| f(\alpha(t)) \right\|  \dot{\alpha}(t) \, dt - \int_{0}^{1} \left\| g(\beta(t)) \right\|  \dot{\beta}(t) \, dt\right| =\left|\int_{0}^{1} \left\| f(u) \right\| \, du - \int_{0}^{1} \left\| g(v) \right\| \, dv \right|,   
    \end{align*}
    where $u = \alpha(t)$ and $v = \beta(t)$.  After this substitution, the endpoints of the integration domains remain fixed at $a = 0$ and $b = 1$. By the Fundamental Theorem of Calculus, the integral values are only dependent on the antiderivatives  evaluated at the endpoints, which are the same for all trajectories in this case. Therefore, the value of Eq.~\eqref{frechet_type_two_pre} is independent of the particular choice of trajectories $\alpha(t)$ and $\beta(t)$. 

    With regards to the second point, Eq.~\eqref{frechet_type_two_pre} contains the absolute value function $\left| \cdot \right|$, which is non-differentiable at the origin. This feature can potentially impede the progress of gradient-based optimization techniques. Furthermore, the absolute value function appears outside of the integrand. This can cause undesirable numerical cancellations between positive and negative values during the numerical integration process. 
    
    For the two reasons above, we suggest taking the upper bound of Eq.~\eqref{frechet_type_two_pre} as follows
    \begin{align}
        \nonumber \left| I(F) - I(G) \right| &= \left| \int_{0}^{1} \left( \left\| f(\alpha(t)) \right\| \dot{\alpha}(t)   - \left\| g(\beta(t)) \right\|  \dot{\beta}(t)  \right) dt \right| \\[1.0ex]
       \nonumber &\leq   \int_{0}^{1} \left| \left\| f(\alpha(t)) \right\| \dot{\alpha}(t)   - \left\| g(\beta(t)) \right\|  \dot{\beta}(t)  \right| dt  \\[1.0ex]
       \nonumber &=   \int_{0}^{1} \left| \left\| f(\alpha(t)) \dot{\alpha}(t) \right\|    - \left\| g(\beta(t)) \dot{\beta}(t) \right\| \right| dt \\[1.0ex]
       &\leq  \int_{0}^{1} \left\| f(\alpha(t)) \dot{\alpha}(t)    -  g(\beta(t)) \dot{\beta}(t)  \right\| dt, \label{upper_bound}
    \end{align}
    where we have used the absolute homogeneity of norms on the third line, and the reverse triangle inequality in Euclidean space on the fourth line. We can now utilize Eq.~\eqref{upper_bound} to define the following integral Fr\'echet distance
    \begin{align}
    \fdist(f,g) &:= \inf_{\alpha, \beta \in \homeo} \int_{0}^{1} \left\| f(\alpha(t)) \dot{\alpha}(t) - g(\beta(t)) \dot{\beta}(t) \right\| dt. \label{integral_frechet}
    \end{align}
\end{enumerate}

\begin{remark}
    Evidently, the two approaches for leveraging the definition of the path integral  produce significantly different formulas for the integral Fr\'echet distance---as shown by  Eqs.~\eqref{frechet_type_one} and \eqref{integral_frechet}. 
    As a result, it is necessary for us to evaluate the relative benefits of these different approaches based on the ability of the resulting distances to satisfy the mathematical properties of a metric: i.e.~non-negativity, symmetry, identity of indiscernibles, and the triangle inequality (as mentioned previously). A detailed analysis of each distance appears in the following two sections.
\end{remark}

\subsection{Properties of the Fr\'echet Distance in Equation~\eqref{frechet_type_one}}

Let us first examine the behavior of the integral Fr\'echet distance in Eq.~\eqref{frechet_type_one}. The distance $\standdist(\cdot,\cdot)$ satisfies the requirements of non-negativity and symmetry by inspection. Furthermore, the identity of indiscernibles is satisfied if we consider the equivalence relation given by Eq.~\eqref{reparam_equiv}. We note that Eq.~\eqref{reparam_equiv} appears in Section~\ref{sec:equiv_relate_appendix} of the Appendix.


Finally, we must determine if the triangle inequality holds for Eq.~\eqref{frechet_type_one}. Unfortunately, the answer is likely negative. Buchin demonstrated that the triangle inequality fails to hold for the weak variant of Eq.~\eqref{frechet_type_one}---see Chapter 6 of~\cite{buchin2007computability}. However, it can be shown that the following hybrid triangle inequality holds if we enforce speed limits on the trajectories.

\begin{lemma}
    Consider curves $f(t) \in \mathcal{F}$, $g(t) \in \mathcal{F}$, and $h(t) \in \mathcal{F}$. The following hybrid triangle inequality holds for the integral Fr\'echet distance in Eq.~\eqref{frechet_type_one}
    \begin{align}
    \standdist\left(f,h\right) \leq C(M,N) \left(\standdist\left(f,g\right) + \standdist\left(g,h\right) \right) + \mathcal{E}(g),
    \end{align}
    where the constant is
    \begin{align}
        C(M,N) := \frac{N}{M} \sqrt{\frac{N^2+M^2}{2M^2}},
        \label{constant_hybrid}
    \end{align}
    the additive offset is
    \begin{align}
        \mathcal{E}(g) := \frac{N}{M} \sup_{\gamma,\delta \in \homeo} \int_{0}^{1}  \left\|g(\gamma(t)) - g(\delta(t)) \right\|  \sqrt{\dot{\gamma}(t)^2 + \dot{\delta}(t)^2}  dt,
        \label{offset_hybrid}
    \end{align}
    and $M$ and $N$ are the lower and upper \emph{speed limits} on trajectory traversal---see Eq.~\eqref{homeo_def}. 
    \label{hybrid_triangle_lemma}
\end{lemma}

\begin{proof}
    The proof appears in Appendix~\ref{sec:proof_lemma_hybrid}.
\end{proof}

\begin{remark}
    The hybrid triangle inequality in Lemma~\ref{hybrid_triangle_lemma} depends on the ratio $N/M$. Evidently, the inequality becomes less useful as this ratio grows, i.e.~as the separation between the upper and lower speed limits grows. 
\end{remark}


\subsection{Properties of the Fr\'echet Distance in Equation~\eqref{integral_frechet}}

Now, let us examine the behavior of the integral Fr\'echet distance in Eq.~\eqref{integral_frechet}. The distance $\fdist(\cdot,\cdot)$ clearly satisfies the requirements of non-negativity and symmetry. The identity of indiscernibles is also satisfied in accordance with the equivalence relation in Eq.~\eqref{speed_reparam_equiv}.  We note that Eq.~\eqref{speed_reparam_equiv} appears in Section~\ref{sec:equiv_relate_appendix} of the Appendix.
Finally, one may show that an additive-offset version of the triangle inequality holds.

\begin{lemma}
Consider curves $f(t) \in \mathcal{F}$, $g(t) \in \mathcal{F}$, and $h(t) \in \mathcal{F}$. The following additive-offset triangle inequality holds for the integral Fr\'echet distance defined in Eq.~\eqref{integral_frechet}
    \begin{align}
    \fdist\left(f,h\right) \leq \fdist\left(f,g\right) + \fdist\left(g,h\right) + \mathcal{E}(g),
    \label{offset_triangle_simplified}
    \end{align}
    where
    \begin{align}
        \mathcal{E}(g) := \sup_{\gamma,\delta \in \homeo} \int_{0}^{1} \left\| g(\gamma(t)) \dot{\gamma}(t) - g(\delta(t)) \dot{\delta}(t) \right\|  dt.
        \label{offset_simplified}
    \end{align}
\label{offset_triangle_lemma}
\end{lemma}

\begin{proof}
    The proof appears in Appendix~\ref{sec:proof_lemma_offset}.
\end{proof}

\begin{remark}
    Evidently, the integral Fr\'echet distance in Eq.~\eqref{integral_frechet} has an advantage over the Fr\'echet distance in Eq.~\eqref{frechet_type_one}, as the former satisfies a stronger version of the triangle inequality (the additive-offset triangle inequality in Lemma~\ref{offset_triangle_lemma}), whereas the latter satisfies a weaker version (the hybrid triangle inequality in Lemma~\ref{hybrid_triangle_lemma}). For this reason, we prefer the Fr\'echet distance in Eq.~\eqref{integral_frechet}.
    \label{comparison_remark}
\end{remark}

\begin{remark}
    One may observe that the result in Lemma~\ref{offset_triangle_lemma} does not explicitly depend on the trajectory speed limits $M$ and $N$. However, it is often still useful to enforce speed limits on the trajectories, as this reduces the size of the optimization space, and (in our experience) reduces the cost of numerical computations.
\end{remark}


\section{Numerical Results} \label{sec:numerical_results}

In this section, we evaluate both integral Fr\'echet distances (Eqs.~\eqref{frechet_type_one} and \eqref{integral_frechet}), and their ability to satisfy the standard triangle inequality, and variants thereof. We also compare the integral distances against the discrete Fr\'echet distance (Eq.~\eqref{discrete_frechet}).

We note that Appendix~\ref{sec:numerical_setup} contains a  description of the implementation details and specific test parameters for the numerical experiments. Moreover, Appendix~\ref{sec:testing_new_integral_distance} contains additional numerical experiments which we performed on the integral Fr\'echet distance in Eq.~\eqref{integral_frechet}.

\subsection{Triangle Inequality Demonstration}
\begin{figure}[h!]
    \centering
    \includegraphics[width=0.5\linewidth]{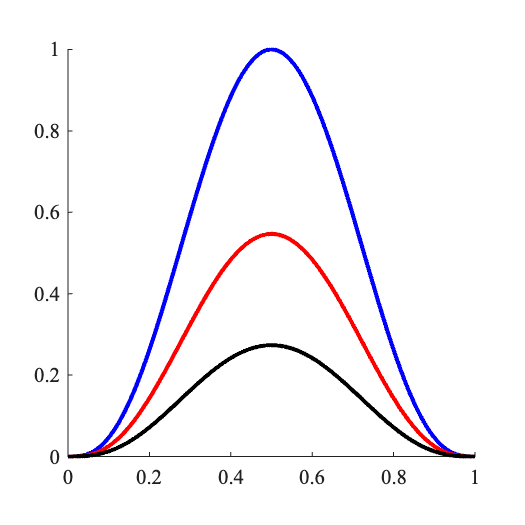}
    \caption{Visualization of Gaussian-shaped curves: $g_A$ (blue), $g_B$ (red), and $g_C$ (black).}
    \label{fig:trig_geometry}
\end{figure}

In order to numerically assess the standard triangle inequality, hybrid triangle inequality, and additive-offset triangle inequality, we constructed three Gaussian-shaped B\'ezier curves. We measured pairwise distances between these curves using the discrete Fr\'echet distance in Eq.~\eqref{discrete_frechet}, the integral Fr\'echet distance in Eq.~\eqref{frechet_type_one}, and our new integral Fr\'echet distance in Eq.~\eqref{integral_frechet}. The three curves, $g_A$, $g_B$, and $g_C$ were constructed with control points
%
\begin{align*}
\left\{ p_i \right\}_{A} &= [(0,0),(1/7,0),(2/7,0),(3/7,64/35),(4/7,64/35),(5/7,0),(6/7,0),(1,0)], \\[1.0ex]
\left\{ p_i \right\}_{B} &= [(0,0), (1/7,0), (2/7,0), (3/7,1), (4/7,1), (5/7,0), (6/7,0), (1,0)],  \\[1.0ex]
\left\{p_i \right\}_{C} &=[(0,0),(1/7,0),(2/7,0),(3/7,1/2),(4/7,1/2),(5/7,0),(6/7,0),(1,0)].
\end{align*}
%
%
These curves possess distinct peaks, as shown in Figure~\ref{fig:trig_geometry}. All three curves are symmetric (left-to-right) about the point $x=0.5$, and each curve is identically equal to zero at the endpoints $x=0$ and $x=1$.

%

In order to evaluate the results of the subsequent numerical experiments, it was necessary for us to introduce some additional notation. Recall that the standard triangle inequality can be written as
\begin{align*}
    d(f,h) \leq d(f,g) + d(g,h).
\end{align*}
Therefore, if we define the \emph{standard triangular difference}
\begin{align}
\Delta_{\mathrm{stand}}(f,h; g) := (d(f,g) + d(g,h)) - d(f,h),
\end{align}
then we expect that 
\begin{align*}
    0 \leq \Delta_{\mathrm{stand}}(f,h; g).
\end{align*}
In a similar fashion, we recall the hybrid triangle inequality
\begin{align*}
    d(f, h) \leq \mathcal{C}\left(d(f, g) + d(g, h)\right) + \mathcal{E}(g),
\end{align*}
and we define the \emph{hybrid triangular difference}
\begin{align}
     \Delta_{\mathrm{hybrid}}(f,h;g) := (\mathcal{C}\left(d(f, g) + d(g, h)\right) + \mathcal{E}(g)) - d(f, h).
\end{align}
Following the same pattern, the additive-offset triangle inequality is expressed as
\begin{align*}
    d(f,h) \leq d(f,g) + d(g,h) + \mathcal{E}(g),
\end{align*}
and we define the \emph{offset triangular difference}
\begin{align}
     \Delta_{\mathrm{offset}}(f,h;g) &:= (d(f,g) + d(g,h) + \mathcal{E}(g)) - d(f,h) = \Delta_{\mathrm{stand}}(f,h;g) + \mathcal{E}(g).
\end{align}
In what follows, we computed $\Delta_{\mathrm{stand}}$, $\Delta_{\mathrm{hybrid}}$, and $\Delta_{\mathrm{offset}}$ in order to assess if the triangle inequality, the hybrid triangle inequality, and the additive-offset triangle inequality were satisfied.

We began our numerical experiments by evaluating the standard pointwise Fr\'echet distance (Eq.~\eqref{discrete_frechet}). The pairwise discrete distances between curves $g_A, g_B$ and $g_C$ are  as follows:
\begin{align*}
    \ddist\left(g_A,g_B \right) = 0.45312, \quad &&\ddist\left( g_B, g_C \right) = 0.27344, \quad  &&\ddist\left( g_A, g_C \right) = 0.72656.
\end{align*}
Evidently, the discrete Fr\'echet distance satisfies the standard triangle inequality, as the values of $ \Delta_{\mathrm{stand}}$ take the following form
\begin{align*}
    \Delta_{\mathrm{stand}}(g_B,g_C; g_A) = 0.90624, \qquad
    \Delta_{\mathrm{stand}}(g_A,g_C; g_B) = 0, \qquad
    \Delta_{\mathrm{stand}}(g_A,g_B; g_C) = 0.54688.
\end{align*}
These values are all $\geq 0$. This result is consistent with theoretical expectations.

Next, we evaluated both the traditional and new integral Fr\'echet distances (Eqs.~\eqref{frechet_type_one} and \eqref{integral_frechet}) for all three curves. The integral distances were computed for different speed-limit pairs $(M,N)$: (1.0, 1.0), (0.95, 1.05), (0.9, 1.11), (0.85, 1.18), and (0.8, 1.25). 
The resulting distances are presented in Tables~\ref{tab:experiment_two_brakatsoulas} and~\ref{tab:experiment_two}, respectively. In addition, Tables~\ref{tab:experiment_two_standard_brakatsoulas} and~\ref{tab:experiment_two_standard} assesses the ability of the distances to satisfy the standard triangle inequality.  \textbf{Note that all tables appear in Section~\ref{sec:tables} of the Appendix.}

Tables~\ref{tab:experiment_two_standard_brakatsoulas} and~\ref{tab:experiment_two_standard} clearly show that the integral Fr\'echet distances fail to satisfy the standard triangle inequality in some cases. The inequality is always satisfied for $M = 1$ and $N = 1$; however, other combinations of $M$ and $N$ can result in failure to satisfy the inequality. This is not a surprise, in light of the theoretical analysis which appeared earlier in this paper. To address this issue, we turn to the modified triangle inequalities defined in Lemmas~\ref{hybrid_triangle_lemma} and~\ref{offset_triangle_lemma}. In order to evaluate the modified inequalities, we needed to first compute the corresponding offsets. The offset values are summarized in Tables~\ref{tab:offset_results_brakatsoulas} and~\ref{tab:offset_results}.

After computing the offsets, we calculated the corresponding $\Delta_{\mathrm{hybrid}}$ and $\Delta_{\mathrm{offset}}$ values. These values are summarized in Tables~\ref{tab:experiment_two_offset_brakatsoulas} and~\ref{tab:experiment_two_offset}. 

From Tables~\ref{tab:experiment_two_offset_brakatsoulas} and~\ref{tab:experiment_two_offset}, it is clear that all $\Delta_{\mathrm{hybrid}}$ and $\Delta_{\mathrm{offset}}$ values are $\geq 0$. As a result, both the hybrid and additive-offset triangle inequalities are satisfied for the integral Fr\'echet distances in Eqs.~\eqref{frechet_type_one} and \eqref{integral_frechet}, respectively. This is expected, as it agrees with the predictions  of Lemmas~\ref{hybrid_triangle_lemma} and~\ref{offset_triangle_lemma}. Furthermore, a direct comparison between these triangular differences shows that $\Delta_{\mathrm{hybrid}}\geq\Delta_{\mathrm{offset}}$, validating the tighter nature of the additive-offset upper bound highlighted in Remark~\ref{comparison_remark}. Naturally, this further supports our claim that the new integral Fr\'echet distance (Eq.~\eqref{integral_frechet}) satisfies a stricter variant of the triangle inequality. Nevertheless, since both integral Fr\'echet distances satisfy their respective modified triangle inequalities, both are suitable for making pairwise comparisons within sets of continuous curves.

Finally, it is important to note that calculating the offset $\mathcal{E}(g)$ (see Eqs.~\eqref{offset_hybrid} and \eqref{offset_simplified}) requires additional computational effort, in comparison to the effort required for the standard triangle inequality. Fortunately, this cost is relatively small. For example, we can compute $\mathcal{E}(g)$ for all curves in a set of $k$ curves. This requires $k$ distance computations. Thereafter, we can simply choose the curve from the set which has the smallest value of $\mathcal{E}(g)$, and designate this curve as the reference curve $g_0$. This ensures that the upper bound for either modified triangle inequality is as strict as possible. Thereafter, all pairwise distances can be estimated using $\mathcal{E}(g_0)$, the $(k-1)$ distances to $g_0$, and the hybrid or additive-offset triangle inequality. The total number of distance computations is $(k-1) + k = 2k-1$, which is still $\mathcal{O}(k)$. In this way, both formulations provide the effectiveness of a traditional pointwise metric alongside the robustness of an integral formulation; however, because the new integral distance satisfies the stricter additive-offset inequality, it tends to yield better estimates in practice.

\section{Conclusion} \label{sec:conclusion}

In this work, we propose a novel integral Fr\'echet distance for measuring the dissimilarity of curves. We compare and contrast this new integral distance with the (traditional) integral distance of Brakatsoulas et al.~\cite{brakatsoulas2005map}. Careful analysis reveals that both integral Fr\'echet distances satisfy three of the four requirements of a  mathematical metric: namely, non-negativity, symmetry, and the identity of indiscernibles. The fourth requirement---the triangle inequality---does not appear to be exactly satisfied by either integral distance. Fortunately, we succeed in proving that the traditional integral Fr\'echet distance satisfies a hybrid triangle inequality, and that the new integral distance satisfies an additive-offset triangle inequality. These results hold under moderate assumptions on the trajectories. Our analysis of the modified triangle  inequalities appears to be novel, as we are unaware of any similar work in the literature. In addition, we note that the additive-offset triangle inequality is a stricter (tighter) inequality than the hybrid inequality. Since the stricter inequality only holds for the new integral Fr\'echet distance, we contend that the new distance is superior to the traditional distance (in this respect). Thereafter, we perform several numerical  experiments which compare the new integral Fr\'echet distance to the discrete (pointwise) Fr\'echet distance, and the traditional integral Fr\'echet  distance. These experiments highlight the practical advantages of the new integral Fr\'echet distance relative to its counterparts. These experiments also verify the conclusions of the aforementioned theoretical analysis.


\bibliography{./lipics-v2021-sample-article}

\section*{AI statement}
We used Google Gemini to search for references.

\appendix
\section{Identity of Indiscernibles}
\label{sec:equiv_relate_appendix}

In this section, we analyze the identity of indiscernibles for curves, and explain the origins of \emph{reparameterization equivalence} and \emph{speed-weighted reparameterization equivalence}.

\subsection{Fundamentals}

In order to enforce the identity of indiscernibles, one usually requires that $d(f,g) = 0$ if and only if $f(t) = g(t)$ for $t \in [0,1]$. This condition is slightly  different than the condition we provided in Section~\ref{sec:math_requirements}, as the expression $f \simeq g$ has been replaced by $f = g$. The exact, pointwise identity between $f$ and $g$ which is implied by the `$=$' sign is not well-suited for parameter-based distances such as the Fr\'echet distance. Instead, these distances often satisfy a \emph{reparameterization equivalence} in which $d(f,g) = 0$ if and only if there exists at least one pair of continuous trajectories  $\varOne(t)$ and $\varTwo(t) \in \Gamma$ such that
\begin{align}
    f(\varOne(t)) = g(\varTwo(t)), \qquad \forall t \in [0,1]. \label{reparam_equiv}
\end{align}
Naturally, the concept of reparameterization equivalence is a weaker notion than standard, pointwise equivalence. In particular, if we set
\begin{align*}
    f(t) = t, \qquad g(t) = t^k
\end{align*}
for some $k \in \mathbb{N}$ and
\begin{align*}
    \varOne(t) = t^k, \qquad \varTwo(t) = t,
\end{align*}
we find that
\begin{align*}
    f(\varOne(t)) = g(\varTwo(t)) = t^k, \qquad \forall t \in [0,1].
\end{align*}
Evidently, $t$ and $t^k$ are not pointwise equivalent unless $k = 1$, but they \emph{are} reparameterization equivalent in accordance with Eq.~\eqref{reparam_equiv}. 

We can introduce an additional notion of equivalence called \emph{speed-weighted reparameterization equivalence}. Here, we insist that
\begin{align}
    \dot{\varOne}(t) f(\varOne(t)) = \dot{\varTwo}(t) g(\varTwo(t)), \qquad \forall t \in [0,1]. \label{speed_reparam_equiv}
\end{align}
This type of equivalence is (also) a weaker notion than pointwise equivalence. In particular, if we set
\begin{align*}
    f(t) =2t, \qquad g(t) = (k+1)t^k,
\end{align*}
for some $k \in \mathbb{N}$ and
\begin{align*}
    \varOne(t) = t^{k+1}, \qquad \varTwo(t) = t^2,
\end{align*}
we obtain
\begin{align*}
    \dot{\varOne}(t) f(\varOne(t)) = \dot{\varTwo}(t) g(\varTwo(t)) = 2(k+1)t^{2k+1}, \qquad \forall t \in [0,1].
\end{align*}
Again, $t$ and $t^k$ are not pointwise equivalent unless $k = 1$, but they are speed-weighted reparameterization equivalent in accordance with Eq.~\eqref{speed_reparam_equiv}.

We note that the equivalence relations in Eqs.~\eqref{reparam_equiv} and \eqref{speed_reparam_equiv} may appear somewhat arbitrary in nature. However, they \emph{can} be obtained in a mathematically rigorous fashion. We encourage the interested reader to consult Section~\ref{sec:reparam_details} for details. 

In order to clarify and summarize our ideas, we say that 
\begin{align*}
    f(t) = g(t), \qquad \forall t \in [0,1],
\end{align*}
if $f$ and $g$ are pointwise equivalent, and we say that
\begin{align*}
    f(t) \simeq g(t), \qquad \forall t \in [0,1],
\end{align*}
if $f$ and $g$ are reparameterization equivalent, or speed-weighted reparameterization equivalent. Evidently, $f = g$ implies $f \simeq g$ in all cases.

Based on the discussion above, one may think of the integral distance $d(\cdot,\cdot)$ as a \emph{pseudometric} with respect to the pointwise equivalence condition, and a \emph{metric} with respect to the equivalence classes of functions defined by Eqs.~\eqref{reparam_equiv} and \eqref{speed_reparam_equiv}. In this work, when we refer to $d(\cdot,\cdot)$ as a metric, the intended meaning should be interpreted in accordance with the latter perspective.

\subsection{Revisiting Eqs.~\eqref{reparam_equiv} and \eqref{speed_reparam_equiv}} \label{sec:reparam_details}

Let us begin by introducing the following indefinite integrals of the curves $f(t) \in \mathbb{R}^n$ and $g(t) \in \mathbb{R}^n$
\begin{align}
    \int f(\varOne(t)) d\varOne &= \int f(\varOne(t)) \dot{\varOne}(t) dt = F(\varOne(t)) + C_1, \\
    \int g(\varTwo(t)) d\varTwo &= \int g(\varTwo(t)) \dot{\varTwo}(t) dt = G(\varTwo(t)) + C_2,
\end{align}
where $F(\varOne(t)) \in \mathbb{R}^n$ and $G(\varTwo(t)) \in \mathbb{R}^n$ are antiderivatives, and $C_1 \in \mathbb{R}^n$ and $C_2 \in \mathbb{R}^n$ are constant vectors. One may obtain the equivalence relations in Eqs.~\eqref{reparam_equiv} and \eqref{speed_reparam_equiv} by carefully taking derivatives of the antiderivative functions $F(\varOne(t))$ and $G(\varTwo(t))$ above, and then setting these derivatives equal to one another. In particular, we can compute the necessary derivatives as follows
\begin{align*}
    \frac{d}{d\varOne} \left[ F(\varOne(t)) \right] = f(\varOne(t)), \qquad \frac{d}{dt} \left[ F(\varOne(t)) \right] = f(\varOne(t)) \dot{\varOne}(t),
\end{align*}
and
\begin{align*}
    \frac{d}{d\varTwo} \left[ G(\varTwo(t)) \right] = g(\varTwo(t)), \qquad \frac{d}{dt} \left[ G(\varTwo(t)) \right] = g(\varTwo(t)) \dot{\varTwo}(t).
\end{align*}
Suppose we require that
\begin{align*}
     \frac{d}{d\varOne} \left[ F(\varOne(t)) \right] = \frac{d}{d\varTwo} \left[ G(\varTwo(t)) \right],
\end{align*}
then we obtain the following equivalence relation
\begin{align}
    f(\varOne(t)) = g(\varTwo(t)),
\end{align}
which is identical to the relation in Eq.~\eqref{reparam_equiv}. 
%
In a similar fashion, suppose we require that
\begin{align*}
    \frac{d}{dt} \left[ F(\varOne(t)) \right] = \frac{d}{dt} \left[ G(\varTwo(t)) \right],
\end{align*}
then we obtain the following equivalence relation
\begin{align}
    f(\varOne(t)) \dot{\varOne}(t) = g(\varTwo(t)) \dot{\varTwo}(t),
\end{align}
which is identical to the relation in Eq.~\eqref{speed_reparam_equiv}. 

In accordance with the discussion above, Eq.~\eqref{reparam_equiv} naturally arises by taking derivatives of the antiderivatives $F(\varOne(t))$ and $G(\varTwo(t))$ with respect to the trajectories $\varOne(t)$ and $\varTwo(t)$. Conversely, Eq.~\eqref{speed_reparam_equiv} naturally arises by taking derivatives of the same antiderivatives with respect to the parameter $t$.

\section{Proofs of Key Results}

\subsection{Proof of Lemma~\ref{hybrid_triangle_lemma}} \label{sec:proof_lemma_hybrid}

We begin by considering the definition of the integral Fr\'echet distance (Eq.~\eqref{frechet_type_one}). This definition contains the infimum, which is the greatest lower bound. As a result, there must exist some trajectories $\aone(t), \bone(t), \atwo(t), \btwo(t) \in \homeo$, such that
    \begin{align}
        \nonumber &\inf_{\alpha,\beta \in \homeo} \int_{0}^{1}  \left\| f(\alpha(t))  - g(\beta(t)) \right\| \sqrt{(\dot{\alpha}(t))^2 + (\dot{\beta}(t))^2}   dt + \frac{\varepsilon}{2} \\[1.0ex]
        &\geq \int_{0}^{1}  \left\| f(\aone(t))  - g(\bone(t)) \right\| \sqrt{(\dot{\aone}(t))^2 + (\dot{\bone}(t))^2}   dt, 
        \label{triangle_hybrid_one}
    \end{align}
    and
    \begin{align}
        \nonumber &\inf_{\alpha,\beta \in \homeo} \int_{0}^{1}  \left\| g(\alpha(t))  - h(\beta(t)) \right\| \sqrt{(\dot{\alpha}(t))^2 + (\dot{\beta}(t))^2}  dt + \frac{\varepsilon}{2} \\[1.0ex]
        &\geq \int_{0}^{1}  \left\| g(\atwo(t))  - h(\btwo(t)) \right\| \sqrt{(\dot{\atwo}(t))^2 + (\dot{\btwo}(t))^2}  dt.
        \label{triangle_hybrid_two}
    \end{align}
    We can combine Eqs.~\eqref{triangle_hybrid_one} and \eqref{triangle_hybrid_two} in order to obtain
    \begin{align}
        \nonumber & \inf_{\alpha,\beta \in \homeo} \int_{0}^{1}  \left\| f(\alpha(t))  - g(\beta(t)) \right\| \sqrt{(\dot{\alpha}(t))^2 + (\dot{\beta}(t))^2}   dt \\[1.0ex]
         \nonumber &+ \inf_{\alpha,\beta \in \homeo} \int_{0}^{1}  \left\| g(\alpha(t))  - h(\beta(t)) \right\| \sqrt{(\dot{\alpha}(t))^2 + (\dot{\beta}(t))^2}   dt  + \varepsilon \\[1.0ex]
         \nonumber &\geq \int_{0}^{1}  \left\| f(\aone(t))  - g(\bone(t)) \right\| \sqrt{(\dot{\aone}(t))^2 + (\dot{\bone}(t))^2}   dt \\[1.0ex]
         &+ \int_{0}^{1}  \left\| g(\atwo(t))  - h(\btwo(t)) \right\| \sqrt{(\dot{\atwo}(t))^2 + (\dot{\btwo}(t))^2} dt,
    \end{align}
    and thereafter
    \begin{align}
        \nonumber &\standdist\left(f,g\right) + \standdist\left(g,h\right) + \varepsilon \\[1.0ex]
        \nonumber &\geq
        \int_{0}^{1} \left\| f(\aone(t))  - g(\bone(t)) \right\| \sqrt{(\dot{\aone}(t))^2 + (\dot{\bone}(t))^2}   dt  \\[1.0ex]
        &+ \int_{0}^{1}  \left\| g(\atwo(t))  - h(\btwo(t)) \right\| \sqrt{(\dot{\atwo}(t))^2 + (\dot{\btwo}(t))^2}  dt.
         \label{triangle_hybrid_three}
    \end{align}
    The expression (above) contains terms involving $g(\bone(t))$ and $g(\atwo(t))$. We will endeavor to refactor these terms by adding the following \emph{offset} to both sides of Eq.~\eqref{triangle_hybrid_three}
    \begin{align}
       \sqrt{\frac{2M^2}{N^2 + M^2}} \int_{0}^{1}  \left\|g(\bone(t)) - g(\atwo(t)) \right\|  \sqrt{(\dot{\bone}(t))^2 + (\dot{\atwo}(t))^2} dt. 
    \end{align}
    This yields
    \begin{align}
    \nonumber &\standdist\left(f,g\right) + \standdist\left(g,h\right) + \sqrt{\frac{2M^2}{N^2 + M^2}} \int_{0}^{1}  \left\|g(\bone(t)) - g(\atwo(t)) \right\|  \sqrt{(\dot{\bone}(t))^2 + (\dot{\atwo}(t))^2} dt + \varepsilon \\[1.0ex]
    \nonumber &\geq \int_{0}^{1}  \left\| f(\aone(t))  - g(\bone(t)) \right\| \sqrt{(\dot{\aone}(t))^2 + (\dot{\bone}(t))^2}  dt + \int_{0}^{1} \left\| g(\atwo(t))  - h(\btwo(t)) \right\| \sqrt{(\dot{\atwo}(t))^2 + (\dot{\btwo}(t))^2}  dt \\[1.0ex]
    &+ \sqrt{\frac{2M^2}{N^2 + M^2}} \int_{0}^{1}  \left\|g(\bone(t)) - g(\atwo(t)) \right\|  \sqrt{(\dot{\bone}(t))^2 + (\dot{\atwo}(t))^2}  dt. \label{triangle_hybrid_part}
    \end{align}
    In order to proceed forward, we now need to leverage the following identities
    \begin{align}
        \sqrt{(\dot{\alpha}(t))^2 + (\dot{\beta}(t))^2} &\geq  \sqrt{\frac{2M^2}{N^2 + M^2}} \sqrt{(\dot{\alpha}(t))^2 + (\dot{\gamma}(t))^2}, \qquad &&\forall \alpha, \beta, \gamma \in \homeo \label{arc_length_one} \\[1.0ex]
        \sqrt{(\dot{\alpha}(t))^2 + (\dot{\beta}(t))^2} &\geq \frac{M}{N} \sqrt{(\dot{\gamma}(t))^2 + (\dot{\delta}(t))^2}, \qquad &&\forall \alpha, \beta, \gamma, \delta \in \homeo. \label{arc_length_two}
    \end{align}
    The first identity in Eq.~\eqref{arc_length_one} can be obtained by the following argument. Let us introduce the ratio 
    \begin{align}
          \frac{(\dot{\alpha}(t))^2 + (\dot{\beta}(t))^2}{(\dot{\alpha}(t))^2 + (\dot{\gamma}(t))^2} \geq \frac{(\dot{\alpha}(t))^2 + M^2}{(\dot{\alpha}(t))^2 + N^2}, \label{rat_one}
    \end{align}
    where the inequality follows from the speed limits on $\dot{\beta}(t)$ and $\dot{\gamma}(t)$. Next, we introduce a function $\mathcal{G}$ such that
    \begin{align}
        \mathcal{G}(\dot{\alpha}^2) := \frac{(\dot{\alpha}(t))^2 + M^2}{(\dot{\alpha}(t))^2 + N^2}.
    \end{align}
    Evidently,
    \begin{align}
        \mathcal{G}'(\dot{\alpha}^2) = \frac{(\dot{\alpha}(t))^2 + N^2 - (\dot{\alpha}(t))^2 - M^2}{\left((\dot{\alpha}(t))^2 + N^2\right)^2} = \frac{N^2 - M^2}{\left((\dot{\alpha}(t))^2 + N^2\right)^2} \geq 0. 
    \end{align}
    Since the derivative of $\mathcal{G}$ is non-negative, $\mathcal{G}$ is non-decreasing. Therefore, the minimum is attained when $\dot{\alpha}^2 = M^2$. Substituting this result back into Eq.~\eqref{rat_one} yields
    \begin{align}
        \frac{(\dot{\alpha}(t))^2 + (\dot{\beta}(t))^2}{(\dot{\alpha}(t))^2 + (\dot{\gamma}(t))^2} \geq \frac{2 M^2}{M^2 + N^2}. \label{rat_two}
    \end{align}
    Upon taking the square root of both sides of Eq.~\eqref{rat_two}, we obtain Eq.~\eqref{arc_length_one}.

    The second identity (Eq.~\eqref{arc_length_two}) can be obtained in a simpler fashion. In particular, one may introduce the ratio
    \begin{align}
          \frac{(\dot{\alpha}(t))^2 + (\dot{\beta}(t))^2}{(\dot{\gamma}(t))^2 + (\dot{\delta}(t))^2} \geq \frac{2M^2}{2N^2} = \frac{M^2}{N^2}, \label{rat_three}
    \end{align}
    where the inequality follows from the speed limits on $\dot{\alpha}(t)$, $\dot{\beta}(t)$, $\dot{\gamma}(t)$, and $\dot{\delta}(t)$. Upon taking the square root of both sides of Eq.~\eqref{rat_three}, we obtain Eq.~\eqref{arc_length_two}.
    
    Now, let us return our attention to Eq.~\eqref{triangle_hybrid_part}. On  substituting Eqs.~\eqref{arc_length_one} and \eqref{arc_length_two} into Eq.~\eqref{triangle_hybrid_part}, one obtains
    \begin{align}
    \nonumber &\standdist\left(f,g\right) + \standdist\left(g,h\right) + \sqrt{\frac{2M^2}{N^2 + M^2}} \int_{0}^{1}  \left\|g(\bone(t)) - g(\atwo(t)) \right\|  \sqrt{(\dot{\bone}(t))^2 + (\dot{\atwo}(t))^2} dt + \varepsilon \\[1.0ex]
    \nonumber & \geq \sqrt{\frac{2M^2}{N^2 + M^2}} \Bigg[ \int_{0}^{1} \left\| f(\aone(t))  - g(\bone(t)) \right\| \sqrt{(\dot{\atwo}(t))^2 + (\dot{\bone}(t))^2}  dt \\[1.0ex]
    \nonumber &+ \int_{0}^{1} \left\| g(\atwo(t))  - h(\btwo(t)) \right\| \sqrt{(\dot{\atwo}(t))^2 + (\dot{\bone}(t))^2}  dt + \int_{0}^{1}  \left\|g(\bone(t)) - g(\atwo(t)) \right\|  \sqrt{(\dot{\atwo}(t))^2 + (\dot{\bone}(t))^2} dt \Bigg] \\[1.0ex]
    \nonumber &\geq \sqrt{\frac{2M^2}{N^2 + M^2}} \int_{0}^{1}  \left\|f(\aone(t)) - h(\btwo(t)) \right\|  \sqrt{(\dot{\bone}(t))^2 + (\dot{\atwo}(t))^2} dt \\[1.0ex]
    & \geq \frac{M}{N} \sqrt{\frac{2M^2}{N^2 + M^2}} \int_{0}^{1}  \left\|f(\aone(t)) - h(\btwo(t)) \right\|  \sqrt{(\dot{\aone}(t))^2 + (\dot{\btwo}(t))^2}  dt.
    \label{triangle_hybrid_four}
    \end{align}
    In accordance with the standard definitions of the infimum and supremum, the following identities hold
    \begin{align}
        \nonumber &\sup_{\gamma,\delta \in \homeo} \int_{0}^{1}  \left\|g(\gamma(t)) - g(\delta(t)) \right\|  \sqrt{(\dot{\gamma}(t))^2 + (\dot{\delta}(t))^2}  dt \\[1.0ex] &\geq \int_{0}^{1}  \left\|g(\bone(t)) - g(\atwo(t)) \right\|  \sqrt{(\dot{\bone}(t))^2 + (\dot{\atwo}(t))^2}  dt, \label{inf_sup_one} \\[1.0ex]
        \nonumber &\inf_{\alpha,\beta \in \homeo} \int_{0}^{1} \left\|f(\alpha(t)) - h(\beta(t)) \right\|  \sqrt{(\dot{\alpha}(t))^2 + (\dot{\beta}(t))^2} dt \\[1.0ex] &\leq \int_{0}^{1}  \left\|f(\aone(t)) - h(\btwo(t)) \right\|  \sqrt{(\dot{\aone}(t))^2 + (\dot{\btwo}(t))^2}  dt.  \label{inf_sup_two} 
    \end{align}
    Substituting Eqs.~\eqref{inf_sup_one} and \eqref{inf_sup_two} into Eq.~\eqref{triangle_hybrid_four} yields
    \begin{align}
    \nonumber &\standdist\left(f,g\right) + \standdist\left(g,h\right) + \sqrt{\frac{2M^2}{N^2 + M^2}} \sup_{\gamma,\delta \in \homeo} \int_{0}^{1}  \left\|g(\gamma(t)) - g(\delta(t)) \right\|  \sqrt{(\dot{\gamma}(t))^2 + (\dot{\delta}(t))^2}  dt + \varepsilon \\[1.0ex]
    &\geq \frac{M}{N} \sqrt{\frac{2M^2}{N^2 + M^2}} \inf_{\alpha,\beta \in \homeo} \int_{0}^{1}  \left\|f(\alpha(t)) - h(\beta(t)) \right\|  \sqrt{(\dot{\alpha}(t))^2 + (\dot{\beta}(t))^2} dt,
    \end{align}
    or in accordance with Eqs.~\eqref{constant_hybrid} and \eqref{offset_hybrid}
    \begin{align}
        C(M,N) \left(\standdist\left(f,g\right) + \standdist\left(g,h\right)\right) + \mathcal{E}(g) + \varepsilon \geq \standdist\left(f,h\right). \label{triangle_hybrid_five}
    \end{align}
    The desired result is obtained by letting $\varepsilon \rightarrow 0$ in Eq.~\eqref{triangle_hybrid_five}.

\subsection{Proof of Lemma~\ref{offset_triangle_lemma}} \label{sec:proof_lemma_offset}

In order to demonstrate that an additive-offset triangle inequality holds, we begin by leveraging the definition of the infimum in conjunction with Eq.~\eqref{integral_frechet}. The definition of the infimum guarantees that there exists some trajectories $\aone(t), \bone(t), \atwo(t), \btwo(t) \in \homeo$, such that
\begin{align}
    \nonumber &\inf_{\alpha,\beta \in \homeo} \int_{0}^{1} \left\| f(\alpha(t)) \dot{\alpha}(t) - g(\beta(t)) \dot{\beta}(t) \right\| dt + \frac{\varepsilon}{2} \\[1.0ex]
    &\geq \int_{0}^{1} \left\| f(\aone(t)) \dot{\aone}(t) - g(\bone(t)) \dot{\bone}(t) \right\| dt,
    \label{triangle_one}
\end{align}
and
\begin{align}
    \nonumber &\inf_{\alpha,\beta \in \homeo} \int_{0}^{1} \left\| g(\alpha(t)) \dot{\alpha}(t) - h(\beta(t)) \dot{\beta}(t) \right\| dt + \frac{\varepsilon}{2} \\[1.0ex]
    &\geq \int_{0}^{1} \left\| g(\atwo(t)) \dot{\atwo}(t) - h(\btwo(t)) \dot{\btwo}(t) \right\| dt.
    \label{triangle_two}
\end{align}
Upon summing Eqs.~\eqref{triangle_one} and \eqref{triangle_two}, we find that
\begin{align}
    \nonumber & \inf_{\alpha,\beta \in \homeo} \int_{0}^{1} \left\| f(\alpha(t)) \dot{\alpha}(t) - g(\beta(t)) \dot{\beta}(t) \right\| dt \\[1.0ex]
     \nonumber &+ \inf_{\alpha,\beta \in \homeo} \int_{0}^{1} \left\| g(\alpha(t)) \dot{\alpha}(t) - h(\beta(t)) \dot{\beta}(t) \right\| dt + \varepsilon \\[1.0ex]
     &\geq \int_{0}^{1} \left\| f(\aone(t)) \dot{\aone}(t) - g(\bone(t)) \dot{\bone}(t) \right\| dt + \int_{0}^{1} \left\| g(\atwo(t)) \dot{\atwo}(t) - h(\btwo(t)) \dot{\btwo}(t) \right\| dt,
\end{align}
or equivalently
\begin{align}
\nonumber &\fdist\left(f,g\right) + \fdist\left(g,h\right) + \varepsilon \\[1.0ex]
\nonumber &\geq
 \int_{0}^{1} \left\| f(\aone(t)) \dot{\aone}(t) - g(\bone(t)) \dot{\bone}(t) \right\| dt + \int_{0}^{1} \left\| g(\atwo(t)) \dot{\atwo}(t) - h(\btwo(t)) \dot{\btwo}(t) \right\| dt \\[1.0ex]
 &\geq \int_{0}^{1} \left\| f(\aone(t)) \dot{\aone}(t) - g(\bone(t)) \dot{\bone}(t) + g(\atwo(t)) \dot{\atwo}(t) - h(\btwo(t)) \dot{\btwo}(t) \right\| dt.
 \label{triangle_three}
\end{align}
Our objective is to eliminate the terms which contain $g(\bone(t))$ and $g(\atwo(t))$ from the right hand side of Eq.~\eqref{triangle_three}. Towards this end, we can add the following term to both sides of Eq.~\eqref{triangle_three}
\begin{align}
    \int_{0}^{1} \left\| g(\bone(t))   \dot{\bone}(t) - g(\atwo(t))  \dot{\atwo}(t) \right\|  dt. 
\end{align}
As a result, we obtain
\begin{align}
\nonumber &\fdist\left(f,g\right) + \fdist\left(g,h\right) + \int_{0}^{1} \left\| g(\bone(t))   \dot{\bone}(t) - g(\atwo(t))  \dot{\atwo}(t) \right\|  dt + \varepsilon \\[1.0ex]
\nonumber &\geq \int_{0}^{1} \left\| f(\aone(t)) \dot{\aone}(t) - g(\bone(t)) \dot{\bone}(t) + g(\atwo(t)) \dot{\atwo}(t) - h(\btwo(t)) \dot{\btwo}(t) \right\| dt \\[1.0ex]
\nonumber &+  \int_{0}^{1} \left\| g(\bone(t))   \dot{\bone}(t) - g(\atwo(t))  \dot{\atwo}(t) \right\|  dt \\[1.0ex]
& \geq \int_{0}^{1} \left\| f(\aone(t)) \dot{\aone}(t) - h(\btwo(t)) \dot{\btwo}(t) \right\| dt.
\label{triangle_four}
\end{align}
Naturally, the following identities hold
\begin{align}
    \sup_{\gamma,\delta \in \homeo} \int_{0}^{1} \left\| g(\gamma(t)) \dot{\gamma}(t) - g(\delta(t)) \dot{\delta}(t) \right\|  dt &\geq \int_{0}^{1} \left\| g(\bone(t))   \dot{\bone}(t) - g(\atwo(t))  \dot{\atwo}(t) \right\|  dt, \\[1.0ex]
     \inf_{\alpha,\beta \in \homeo} \int_{0}^{1} \left\| f(\alpha(t)) \dot{\alpha}(t) - h(\beta(t)) \dot{\beta}(t) \right\| dt &\leq \int_{0}^{1} \left\| f(\aone(t)) \dot{\aone}(t) - h(\btwo(t)) \dot{\btwo}(t) \right\| dt.  
\end{align}
Substituting these identities into Eq.~\eqref{triangle_four} yields
\begin{align}
\nonumber &\fdist\left(f,g\right) + \fdist\left(g,h\right) + \sup_{\gamma,\delta \in \homeo} \int_{0}^{1} \left\| g(\gamma(t)) \dot{\gamma}(t) - g(\delta(t)) \dot{\delta}(t) \right\|  dt + \varepsilon \\[1.0ex]
&\geq \inf_{\alpha,\beta \in \homeo} \int_{0}^{1} \left\| f(\alpha(t)) \dot{\alpha}(t) - h(\beta(t)) \dot{\beta}(t) \right\| dt,
\end{align}
or equivalently
\begin{align}
    \fdist\left(f,g\right) + \fdist\left(g,h\right) + \mathcal{E}(g) + \varepsilon \geq \fdist\left(f,h\right). \label{triangle_five}
\end{align}
We obtain the desired result by letting $\varepsilon \rightarrow 0$ in Eq.~\eqref{triangle_five}.

\section{Details of Numerical Experiments}\label{sec:numerical_setup}

In this section, we explain the setup of the numerical experiments and discuss the parameters used throughout said experiments. Our discussion applies to the experiments in Section~\ref{sec:numerical_results}.

\subsection{Setup} \label{setup_section}

Throughout the numerical tests, we used different formulations of the Fr\'echet distance to measure distances/gaps between \emph{B\'ezier} curves. B\'ezier curves are well-known polynomial curves defined by a set of discrete control points in conjunction with polynomials of degree~$n$. While other types of curves, such as B-splines, offer additional control over the shapes of the curves, they also introduce another layer of complexity (knot vectors and rational weights) that are outside the scope of this study. A B\'ezier curve $B(t)$ of degree $n$ is defined by a set of $n+1$ control points $p_i \in \mathbb{R}^d$, and is formulated as 
\begin{align}
B(t)=\sum_{i=0}^{n}\binom{n}{i}(1-t)^{n-i}t^i p_i,\ 0\le t\le1.
\label{bezier_def}
\end{align}
In accordance with Eq.~\eqref{bezier_def}, we can explicitly formulate the 1st-5th degree B\'ezier curves as follows
\begin{align}
    \nonumber &B(t)=(1-t)p_0+tp_1. \\[1.0ex]
    \nonumber &B(t)=(1-t)^2p_0+2t(1-t)p_1+t^2p_2. \\[1.0ex]
    \nonumber &B(t)=(1-t)^3p_0+3t(1-t)^2p_1+3t^2(1-t)p_2+t^3p_3. \\[1.0ex]
    \nonumber &B(t)=(1-t)^4p_0+4t(1-t)^3p_1+6t^2(1-t)^2p_2+4t^3(1-t)p_3+t^4p_4. \\[1.0ex]
    \nonumber &B(t)=(1-t)^5p_0+5t(1-t)^4p_1+10t^2(1-t)^3p_2+10t^3(1-t)^2p_3+5t^4(1-t)p_4+t^5p_5.
\end{align}
Now, suppose we construct two B\'ezier curves $B_1(t)$ and $B_2(t)$. For the sake of convenience, and in order to maintain consistency with our previous notation, we re-label these curves as $f$ and $g$, i.e.~we set $f(t) = B_1(t)$ and $g(t) = B_2(t)$. Our objective is to compute the distance between the curves $f$ and $g$ using the discrete Fr\'echet distance (Eq.~\eqref{discrete_frechet}), or the integral Fr\'echet distances (Eqs.~\eqref{frechet_type_one} and \eqref{integral_frechet}). 

The discrete Fr\'echet distance can be computed by evaluating Eq.~\eqref{discrete_frechet} using the dynamic programming algorithm described by Eiter and Mannila~\cite{eiter1994computing}, which minimizes the maximum pairwise distance across monotonically ordered discrete polygonal chains. In this work, we leverage the MATLAB implementation of the discrete Fr\'echet distance developed by Danziger~\cite{danziger2013discrete} to compute this metric. We note that this implementation uses the standard $L_2$ Euclidean norm in $\mathbb{R}^d$ to measure distances between points on the adjacent curves.  

In order to compute the integral Fr\'echet distances between $f$ and $g$, we evaluated Eqs.~\eqref{frechet_type_one} and \eqref{integral_frechet}. Towards this end, we first chose the norm which is contained in the integrands in Eqs.~\eqref{frechet_type_one} and  \eqref{integral_frechet}. In order to maintain consistency with the discrete Fr\'echet distance, we selected the $L_2$ Euclidean norm in $\mathbb{R}^d$. Next, the integrals in Eqs.~\eqref{frechet_type_one} and \eqref{integral_frechet} were evaluated using a numerical quadrature procedure. In particular, we used Gauss quadrature on the interval $[0,1]$ in parametric space. Although alternative quadrature rules such as Clenshaw-Curtis and Newton-Cotes provide stable approximations using $m$ points, they are only exact for polynomials up to degree $m$, and degree $m+1$ if $m$ is odd for Newton-Cotes. Whereas, Gauss quadrature is exact for polynomials of up to degree $2m-1$, providing superior accuracy. 

After choosing the quadrature strategy for the integral Fr\'echet distances, it was still necessary to construct the trajectories $\alpha(t)$ and $\beta(t)$, and minimize over these trajectories (see Eqs.~\eqref{frechet_type_one} and \eqref{integral_frechet}). Evidently, $\alpha(t)$ and $\beta(t)$ are continuous, monotonically increasing curves, which are subject to slope constraints. The family of all such curves is infinite, and it is important to choose an appropriate subset of these curves which are `practically computable'. Towards this end, we chose to approximate the trajectories $\alpha(t)$ and $\beta(t)$ by using a set of piecewise-linear Lagrange polynomials, which interpolated coefficient vectors $a= \left[a_0, a_1, \ldots, a_k, \ldots, a_K \right]^T$ and $b= \left[b_0, b_1, \ldots, b_k, \ldots, b_K \right]^T$ at $K+1$ equally-spaced interpolation points $\left[t_0, t_1, \ldots, t_k, \ldots, t_K \right]$. Formulating trajectories through piecewise-linear approximations provides precise control over the curve geometries, allowing us to enforce the monotonicity constraints and slope bounds required for the integral Fr\'echet distances. In order to compute the desired integrals, the piecewise-linear trajectories were evaluated at the quadrature points. When the quadrature points failed to coincide with the equally-spaced interpolation points---which was often the case---we used the linear Lagrange polynomials to interpolate between adjacent interpolation points.  

Once the piecewise-linear candidate trajectories were constructed, the integral Fr\'echet distance computations were framed as nonlinear constrained optimization problems. These optimization problems consisted of:
\begin{enumerate}
    \item A nonlinear objective function, see Eq.~\eqref{frechet_type_one} or \eqref{integral_frechet}.
    \item Unknown variables, in the form of  trajectory coefficients given by the vectors $a \in \mathbb{R}^{K+1}$ and $b \in \mathbb{R}^{K+1}$.
    \item A set of linear constraints which enforced monotonicity and the associated slope limits. The desired inequalities were enforced via a linear system of equations. For a parametric step size of $\Delta t_k = t_{k+1} - t_{k}$, the constraints enforced on the coefficients were expressed as follows 
    \begin{align*}
        a_0 &=0, \; b_0 = 0, \quad a_K = 1, \; b_K = 1, \\[1.0ex]
        &M \Delta t_k \leq a_{k+1}-a_k\leq N\Delta t_k, \\[1.0ex]
        & M\Delta t_k \leq b_{k+1}-b_k\leq N\Delta t_k.
    \end{align*}
\end{enumerate}
Due to the nonlinearity of the objective functions and number of inequality bounds, we used the Interior-Point method to solve the nonlinear constrained optimization problems. The Interior-Point method is suitable for our problems because it incorporates the inequality bounds into the objective functions via a logarithmic barrier formulation. This approach also honors bound constraints at every iteration, which ensures intermediate trajectory candidates remain within our constraints throughout the iterative process. The optimization is terminated when the Karush-Kuhn-Tucker optimality and maximum constraint violations are satisfied within $10^{-6}$, or when the step size between iterations falls below the step tolerance threshold, set to $10^{-10}$. Throughout the numerical experiments, we used the MATLAB implementation of the Interior-Point method. 

\subsection{Specific Test Parameters}

\begin{figure}[h!]
    \centering
    \includegraphics[width=0.7\linewidth]{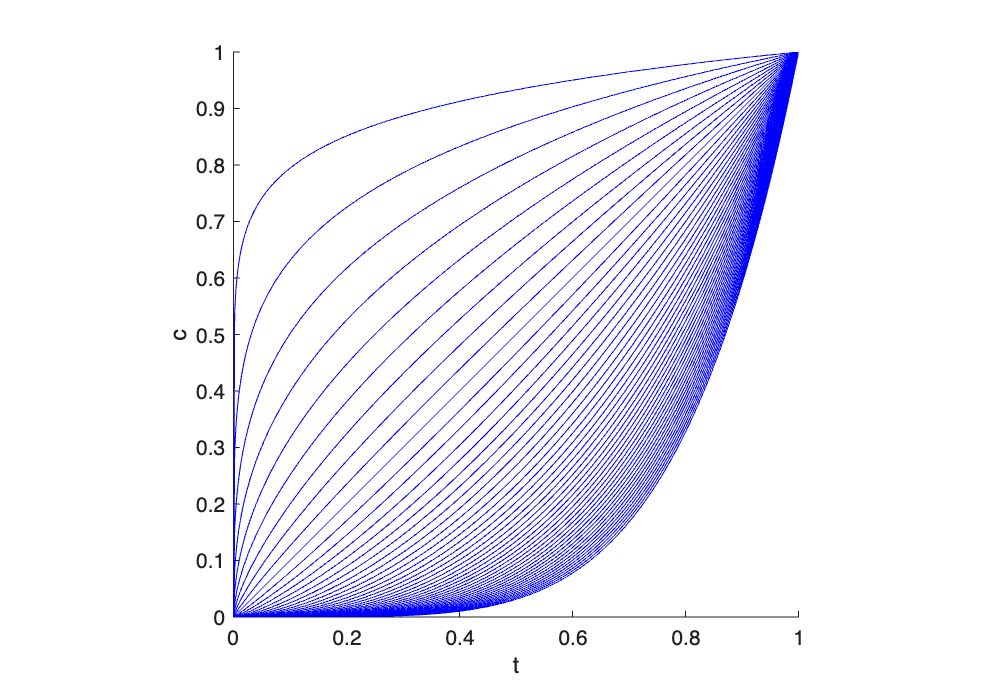}
    \caption{Family of initial trajectory guesses for the integral Fr\'echet distances.}
    \label{fig:trajectory_guesses}
\end{figure}

We computed the integral Fr\'echet distances following the approach from Section~\ref{setup_section}. All integrals were calculated using a high-order, Gauss quadrature rule with 50 points. The trajectories were approximated in a piecewise linear fashion, and each  $\alpha(t)$ and $\beta(t)$ was constructed using 1000 uniformly spaced nodes $\left[t_0, t_1, \ldots, t_{999}\right]$ on the domain $t\in[0,1]$. As a result, the optimization parameters for the trajectories were given by $a = \left[a_0, a_1, \ldots a_{999}\right]^T$ and $b = \left[b_0, b_1, \ldots, b_{999} \right]^T$. In order to decrease the likelihood of the optimization process finding a local minimum, we supplied the optimizer with a range of initial guesses for the trajectories. Each guess was generated using the function $c(t)=t^j$, where $j$ was chosen from the interval $[0.1,5]$, in regular increments of $\Delta j=0.1$. This process generated 50 distinct initial guesses for the trajectories. Each of these trajectories is illustrated in Figure~\ref{fig:trajectory_guesses}. 

We computed the discrete Fr\'echet distance using polygonal chains to approximate the continuous curves in accordance with the approach of~\cite{eiter1994computing}. The chains were constructed based on 1000 uniformly spaced nodes in the parametric domain $t\in[0,1]$. 

\section{Tests of the Fr\'echet Distance in Equation~\eqref{integral_frechet}} \label{sec:testing_new_integral_distance}
In order to demonstrate the capabilities of the new integral Fr\'echet distance (Eq.~\eqref{integral_frechet}), we compared it to the standard discrete Fr\'echet distance (Eq.~\eqref{discrete_frechet}) across multiple test cases.

\subsection{Comparison of Symmetric High-Order B\'ezier Curves}
\label{sec:high-order curves}
\begin{figure}
    \centering
    \includegraphics[width=0.5\linewidth]{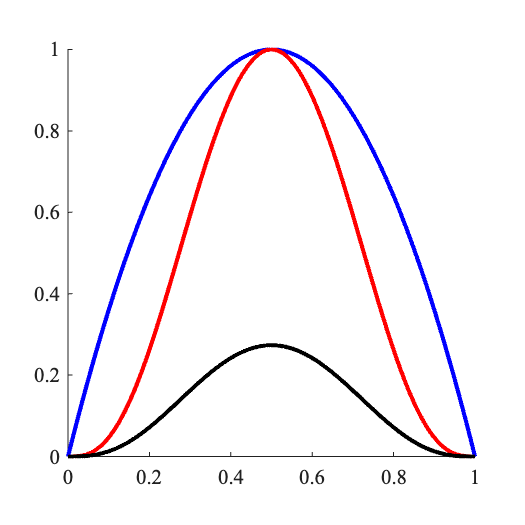}
    \caption{Visualization of high-order B\'ezier curves: $g_\mathrm{dome}$ (blue), $g_\mathrm{gauss}$ (red), and  $g_\mathrm{base}$ (black).}
    \label{fig:dome-gauss}
\end{figure}

For this test, we constructed a baseline (reference) B\'ezier curve, and then measured the distances between it and two adjacent  B\'ezier curves. Naturally, the distances were measured by using the discrete Fr\'echet distance (Eq.~\eqref{discrete_frechet}) and the integral Fr\'echet distance (Eq.~\eqref{integral_frechet}). The baseline curve, denoted by $g_{\mathrm{base}}$, was a 7th-degree B\'ezier curve constructed with control points
\begin{align*}
\left\{p_i \right\}_{\mathrm{base}}=[(0,0),(1/7,0),(2/7,0),(3/7,1/2),(4/7,1/2),(5/7,0),(6/7,0),(1,0)].
\end{align*}
The adjacent curves were a dome-shaped, 3rd-degree B\'ezier curve denoted by $g_{\mathrm{dome}}$, which was constructed with control points 
\begin{align*}
\left\{ p_i \right\}_{\mathrm{dome}} = [(0,0), (1/3,4/3), (2/3,4/3), (1,0)],
\end{align*}
and a Gaussian-shaped 7th-degree Bézier curve denoted by $g_{\mathrm{gauss}}$, which was constructed with control points
\begin{align*}
\left\{ p_i \right\}_{\mathrm{gauss}} = [(0,0),(1/7,0),(2/7,0),(3/7,64/35),(4/7,64/35),(5/7,0),(6/7,0),(1,0)].
\end{align*}
These curves possess distinct geometries, as shown in Figure~\ref{fig:dome-gauss}. The area under each curve is different, despite the fact that all three  curves are symmetric (left-to-right) about the point $x = 0.5$, and each curve is identically equal to zero at  endpoints $x = 0$ and $x = 1$. In particular, the baseline curve has a noticeably smaller peak than the dome-shaped and Gaussian-shaped curves. In addition, the Gaussian-shaped curve approaches zero more rapidly at the domain boundaries, relative to the dome-shaped curve. However, despite their differences, the dome-shaped and Gaussian-shaped curves achieve the exact same maximum value at $x = 0.5$. Due to this identical feature of the curves, one finds that the following discrete Fr\'echet distances (Eq.~\eqref{discrete_frechet}) are identical
\begin{align*}
    \ddist\left( g_{\mathrm{base}}, g_{\mathrm{dome}} \right) = \ddist\left( g_{\mathrm{base}}, g_{\mathrm{gauss}} \right) = 0.72656.
\end{align*}
This result highlights a fundamental limitation of the discrete Fr\'echet distance: it operates strictly as a pointwise measurement between curves. Consequently, in this case, it only captures the absolute maximum pointwise distance between curves, completely ignoring the total area between curves. As a result, the discrete Fr\'echet distance fails to indicate that (on average) the distance between the dome-shaped curve and the baseline curve is larger than the distance between the Gaussian-shaped curve and the baseline curve.

Conversely, the new integral Fr\'echet distance (Eq.~\eqref{integral_frechet}) successfully captures the average distance between curves, over a range of different conditions. In order to see this, we evaluated the integral Fr\'echet distance for different speed-limit pairs $(M,N)$: (1.0, 1.0), (0.95, 1.05), (0.9, 1.11), (0.85, 1.18), and (0.8, 1.25). Under these conditions, we obtained the integral Fr\'echet distances in Table~\ref{tab:experiment_one}.
\begin{table}[h!]
    \centering
    \begin{tabular}{l|l|c|c}
        $M$ & $N$ & $\fdist\left( g_{\mathrm{base}}, g_{\mathrm{dome}} \right)$ & $\fdist\left( g_{\mathrm{base}}, g_{\mathrm{gauss}} \right)$ \\
        \hline
        1.0 & 1.0 & 0.54167 & 0.33214 \\
        0.95 & 1.05 &   0.48708 &    0.28675\\
        0.9 & 1.11 &   0.43489 &    0.28661\\
        0.85 & 1.18 &   0.38570 &    0.26321\\
        0.8 & 1.25 &   0.34036 &    0.24157
    \end{tabular}
    \caption{Integral Fr\'echet distances evaluated between $(g_{\mathrm{base}},g_{\mathrm{dome}})$ and $(g_{\mathrm{base}},g_{\mathrm{gauss}})$. These distances were computed over a range of speed limits $M$ and $N$, using the formulation in Eq.~\eqref{integral_frechet}.}
    \label{tab:experiment_one}
\end{table}

In each case, the integral Fr\'echet distance correctly indicates that the average distance between the dome-shaped curve and the baseline curve is larger than the distance between the Gaussian-shaped curve and the baseline curve. We note that, for different pairs of $(M,N)$, we obtain different estimates for the average distance between curves. Evidently, if $M = 1$ and $N = 1$, the trajectories are not optimized, and instead we are restricted to the case where $\alpha(t) = t$ and $\beta(t) = t$. In this case, our formulation for the integral Fr\'echet distance simply returns a quantity which is closely-related to the area between two curves. When $M < 1$ and $N > 1$, then we obtain a weighted version of the integral between curves. As we discussed earlier, the weighting is directly proportional to the local derivatives of the trajectories. Since $M$ and $N$ enforce speed limits on the trajectories, then we expect that a wider range of trajectories are possible as the gap between $M$ and $N$ increases, and the range of trajectory slopes also increases. Therefore, we expect the optimizer to identify smaller values of the integral Fr\'echet distance between two curves, as the gap between $M$ and $N$ increases. This is exactly what we observe in the numerical results above. 

We note that the range $(M,N)$ should be carefully monitored, as it can have a strong influence on the resulting distance computations---and this influence may not always be positive. In particular, if $N \gg M$, then the range of possible trajectories can become very large, and this places additional strain on the optimization process. Moreover, as $M$ and $N$ grow farther apart, one may obtain counter-intuitive values for the integral Fr\'echet distance. For example, if $M = 0.5$ and $N = 2.0$, we find that 
\begin{align*}
    (M,N) &= (0.5,2.0), \quad &&\fdist\left( g_{\mathrm{base}}, g_{\mathrm{dome}} \right) = 0.12322, \quad  &&\fdist\left( g_{\mathrm{base}}, g_{\mathrm{gauss}} \right) = 0.13631.
\end{align*}
In this case, the integral Fr\'echet distance indicates that the dome-shaped curve is closer to the baseline curve than the Gaussian-curve is to the baseline curve, which is the opposite of expectations. Therefore, for choices of $M$ and $N$ which are relatively close together, we obtain more predictable results, but some care is warranted in  extreme cases. 

\subsection{Comparison of Asymmetric High-Order B\'ezier Curves}
In order to further demonstrate the capabilities of our new integral Fr\'echet distance, we performed two test cases on asymmetric curves. For both cases, we used the same  asymmetric baseline B\'ezier curve, and then measured the distance between it and three distinct B\'ezier curves. The distances were measured by using the discrete Fr\'echet distance (Eq.~\eqref{discrete_frechet}), as well as the integral Fr\'echet distance (Eq.~\eqref{integral_frechet}). We defined the baseline curve, $h_\mathrm{base}$, as a 7th-degree B\'ezier curve constructed with control points
\begin{align*}
\left\{p_i \right\}_{\mathrm{base}}=[(0,0),(1/7,4),(2/7,-5),(3/7,1),(4/7,-1/2),(5/7,3),(6/7,-2),(1,0)].
\end{align*}

\begin{figure}[htbp]
    \centering
    \includegraphics[width=0.5\linewidth]{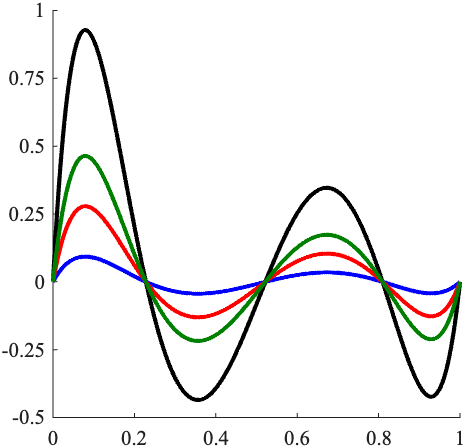}
    \caption{Visualization of asymmetric high-order B\'ezier curves in first test case: $h_{1}$ (blue), $h_{2}$ (red), $h_{3}$ (green), and $h_\mathrm{base}$ (black).}
    \label{fig:asym_scaled}
\end{figure}

\paragraph*{Test 1}
Our first test case compared three curves, $h_{1}$, $h_{2}$, and $h_{3}$,  to $h_\mathrm{base}$. The curves were constructed with control points
\begin{align*}
&\left\{p_i \right\}_{1}=[(0,0),(1/7,2/5),(2/7,-1/2),(3/7,1/10),(4/7,-1/20),(5/7,3/10),(6/7,-1/5),(1,0)], \\[1.0ex]
&\left\{p_i \right\}_{2}=[(0,0),(1/7,6/5),(2/7,-3/2),(3/7,3/10),(4/7,-3/20),(5/7,9/10),(6/7,-3/5),(1,0)], \\[1.0ex]
&\left\{p_i \right\}_{3}=[(0,0),(1/7,2),(2/7,-5/2),(3/7,1/2),(4/7,-1/4),(5/7,3/2),(6/7,-1),(1,0)].
\end{align*}
Unlike the left-to-right symmetric curves analyzed in Section~\ref{sec:high-order curves}, the new baseline and its adjacent curves are asymmetric, as shown in Figure~\ref{fig:asym_scaled}. Furthermore, they feature multiple points of inflection and varying local extrema.  

We computed the discrete Fr\'echet distances between the curves $h_1$, $h_2$, $h_3$ and $h_{\mathrm{base}}$ and obtained the following values
\begin{align*}
    \ddist\left(h_{\mathrm{base}},h_{1} \right) = 0.83504, \quad &&\ddist\left(h_{\mathrm{base}}, h_{2} \right) = 0.64948, \quad  &&\ddist\left(h_{\mathrm{base}}, h_{3} \right) = 0.46391.
\end{align*}

We also evaluated our newly proposed integral Fr\'echet distance over the speed-limit pairs $(M,N)$ from Section~\ref{sec:high-order curves}. The resulting distances are presented in Table~\ref{tab:experiment_one_asym}.
\begin{table}[h!]
    \centering
    \begin{tabular}{l|l|c|c|c}
        $M$ & $N$ & $\fdist\left( h_{\mathrm{base}}, h_{1} \right)$ & $\fdist\left( h_{\mathrm{base}}, h_{2} \right)$ & $\fdist\left( h_{\mathrm{base}}, h_{3} \right)$ \\
        \hline
        1.0 & 1.0   &   0.29591 &   0.23015 &   0.16439 \\
        0.95 & 1.05 &   0.27018 &   0.20209 &   0.13504 \\
        0.9 & 1.11  &   0.24714 &   0.17836 &   0.10977 \\
        0.85 & 1.18 &   0.22448 &   0.15584 &   0.08752 \\
        0.8 & 1.25  &   0.20191 &   0.13226 &   0.06698
    \end{tabular}
    \caption{Integral Fr\'echet distances evaluated between $(h_{\mathrm{base}},h_{\mathrm{1}})$, $(h_{\mathrm{base}},h_{\mathrm{2}})$, and $(h_{\mathrm{base}},h_{\mathrm{3}})$. These distances were computed over a range of speed limits $M$ and $N$, using the formulation in Eq.~\eqref{integral_frechet}.}
    \label{tab:experiment_one_asym}
\end{table}
The integral and discrete Fr\'echet distances demonstrate consistent behavior. As the peaks of the adjacent curves approach the baseline curve, the evaluated distances from the baseline curve decrease accordingly.

\begin{figure}[htbp]
    \centering
    \includegraphics[width=1\linewidth]{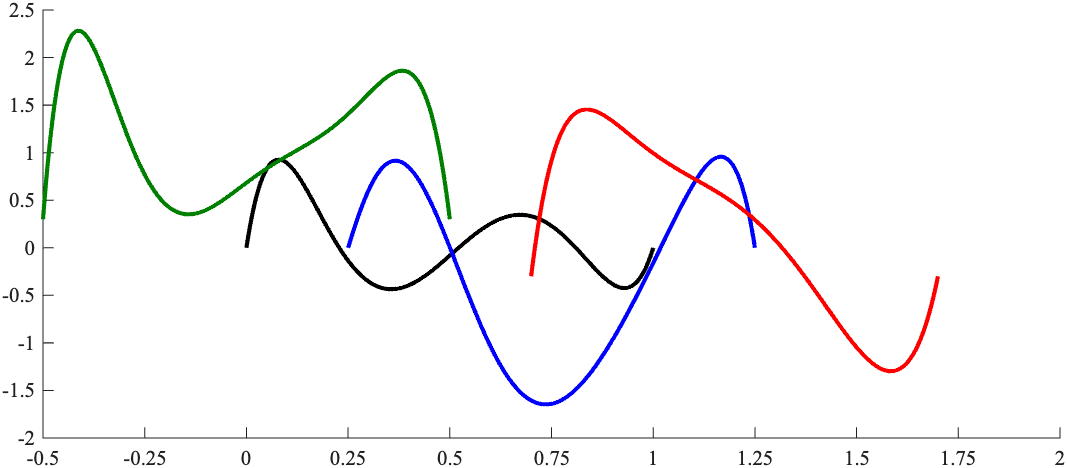}
    \caption{Visualization of asymmetric high-order B\'ezier curves in second test case: $h_{\mathrm{a}}$ (blue), $h_{\mathrm{b}}$ (red), $h_{\mathrm{c}}$ (green), and $h_\mathrm{base}$ (black).}
    \label{fig:asym_shifted}
\end{figure}

\paragraph*{Test 2}
Our second test case compared  $h_{\mathrm{base}}$ against three additional asymmetric B\'ezier curves, $h_{\mathrm{a}}$, $h_{\mathrm{b}}$, and $h_{\mathrm{c}}$. These curves have been shifted and do not share endpoints with $h_{\mathrm{base}}$, as shown in Figure~\ref{fig:asym_shifted}.

The curves were constructed with control points
\begin{align*}
&\left\{p_i \right\}_{\mathrm{a}} = [(0, 0), (1/7, 2), (2/7, 3), (3/7, -10), (4/7, 4), (5/7, -5), (6/7, 4), (1, 0)] + \langle1/4, 0\rangle,\\[1.0ex]
&\left\{p_i \right\}_{\mathrm{b}} = [(0, 0), (1/7, 5), (2/7, -2), (3/7, 3), (4/7, 0), (5/7, 1), (6/7, -3), (1, 0)] + \langle7/10, -3/10\rangle,\\[1.0ex]
&\left\{p_i \right\}_{\mathrm{c}} = [(0, 0), (1/7, 8), (2/7, -9), (3/7, 4), (4/7, 2), (5/7, -3), (6/7, 5), (1, 0)] + \langle-1/2, 3/10\rangle.
\end{align*}
We evaluated the discrete Fr\'echet distances between the curves $h_a$, $h_b$, $h_c$, and $h_{\mathrm{base}}$ and obtained the following
\begin{align*}
    \ddist\left(h_{\mathrm{base}},h_{\mathrm{a}} \right) = 1.23877, \quad &&\ddist\left(h_{\mathrm{base}}, h_{\mathrm{b}} \right) = 1.09288, \quad  &&\ddist\left(h_{\mathrm{base}}, h_{\mathrm{c}} \right) = 1.43996.
\end{align*}
Furthermore, the integral Fr\'echet distances over a range of speed limits $(M,N)$ are presented in Table~\ref{tab:experiment_one_asym_shifted}
\begin{table}[h!]
    \centering
    \begin{tabular}{l|l|c|c|c}
        $M$ & $N$ & $\fdist\left( h_{\mathrm{base}}, h_{\mathrm{a}} \right)$ & $\fdist\left( h_{\mathrm{base}}, h_{\mathrm{b}} \right)$ & $\fdist\left( h_{\mathrm{base}}, h_{\mathrm{c}} \right)$ \\
        \hline
        1.0 & 1.0   &   0.83549 &   1.08878 &   1.23184 \\
        0.95 & 1.05 &   0.63356 &   0.96804 &   1.12487 \\
        0.9 & 1.11  &   0.63356 &   0.84584 &   1.01884 \\
        0.85 & 1.18 &   0.55918 &   0.72336 &   0.91599 \\
        0.8 & 1.25  &   0.46833 &   0.60487 &   0.81815
    \end{tabular}
    \caption{Integral Fr\'echet distances evaluated between $(h_{\mathrm{base}},h_{\mathrm{a}})$, $(h_{\mathrm{base}},h_{\mathrm{b}})$, and $(h_{\mathrm{base}},h_{\mathrm{c}})$. These distances were computed over a range of speed limits $M$ and $N$, using the formulation in Eq.~\eqref{integral_frechet}.}
    \label{tab:experiment_one_asym_shifted}
\end{table}

The discrete Fr\'echet distance indicates that $h_{\mathrm{base}}$ is  closer to $h_{\mathrm{b}}$ than $h_{\mathrm{a}}$. In contrast, the integral Fr\'echet distance consistently identifies $h_{\mathrm{base}}$ as closer to $h_{\mathrm{a}}$ than $h_{\mathrm{b}}$, across every speed-limit pair. This discrepancy occurs because the discrete Fr\'echet distance heavily penalizes the global minimum in $h_{\mathrm{a}}$. In accordance with Figure~\ref{fig:asym_shifted}, $h_{\mathrm{base}}$ shares a much larger overlapping domain with $h_{\mathrm{a}}$, in comparison to $h_{\mathrm{b}}$. Therefore, $h_{\mathrm{base}}$ visually appears to be closer to $h_{\mathrm{a}}$. The new integral Fr\'echet distance correctly captures the intuitive notion of closeness between curves in this case, whereas the discrete distance does not.

\section{Triangle Inequality Tables}\label{sec:tables}

\begin{table}[h!]
    \centering
    \begin{tabular}{l|l|c|c|c}
        $M$ & $N$ & $\standdist\left(g_A,g_B \right)$ & $\standdist\left(g_B,g_C \right)$ & $\standdist\left(g_A,g_C \right)$\\
        \hline
        1.0 & 1.0   &   0.29294 &    0.17678 &    0.46972 \\
        0.95 & 1.05 &   0.24680 &    0.15299 &    0.41977 \\
        0.9 & 1.11  &   0.20971 &    0.13447 &    0.37675 \\
        0.85 & 1.18 &   0.18115 &    0.11944 &    0.33488 \\
        0.8 & 1.25  &   0.15862 &    0.10641 &    0.29661 
    \end{tabular}
    \caption{Integral Fr\'echet distances evaluated between $g_A$, $g_B$, and $g_C$. These distances were computed over a range of speed limits $M$ and $N$, using the formulation in Eq.~\eqref{frechet_type_one}.}
    \label{tab:experiment_two_brakatsoulas}
\end{table}

\begin{table}[h!]
    \centering
    \begin{tabular}{l|l|c|c|c}
        $M$ & $N$ & $\fdist\left(g_A,g_B \right)$ & $\fdist\left(g_B,g_C \right)$ & $\fdist\left(g_A,g_C \right)$\\
        \hline
        1.0 & 1.0   &   0.20714 &    0.12500 &    0.33214 \\
        0.95 & 1.05 &   0.15368 &    0.09972 &    0.28674 \\
        0.9 & 1.11  &   0.15488 &    0.10627 &    0.28661 \\
        0.85 & 1.18 &   0.13332 &    0.09900 &    0.26312 \\
        0.8 & 1.25  &   0.11735 &    0.09228 &    0.24157 
    \end{tabular}
    \caption{Integral Fr\'echet distances evaluated between $g_A$, $g_B$, and $g_C$. These distances were computed over a range of speed limits $M$ and $N$, using the formulation in Eq.~\eqref{integral_frechet}.}
    \label{tab:experiment_two}
\end{table}

\begin{table}[h!]
    \centering
    \begin{tabular}{l|l|c|c|c}
        $M$ & $N$ & $\Delta_{\mathrm{stand}}(g_B, g_C; g_A)$ & $\Delta_{\mathrm{stand}}(g_A, g_C; g_B)$ & $\Delta_{\mathrm{stand}}(g_A, g_B; g_C)$ \\
        \hline
        1.0 & 1.0   &   0.58589 &    0.00000 &    0.35355 \\
        0.95 & 1.05 &   0.51357 &   -0.01998 &    0.32596 \\
        0.9 & 1.11  &   0.45198 &   -0.03257 &    0.30151 \\
        0.85 & 1.18 &   0.39659 &   -0.03429 &    0.27317 \\
        0.8 & 1.25  &   0.34882 &   -0.03158 &    0.24440 
    \end{tabular}
    \caption{Standard triangular differences for the integral Fr\'echet distance in Eq.~\eqref{frechet_type_one} and curves $g_A$, $g_B$, and~$g_C$. These differences quantify the ability of the integral distance to satisfy the standard triangle inequality.}
    \label{tab:experiment_two_standard_brakatsoulas}
\end{table}

\begin{table}[h!]
    \centering
    \begin{tabular}{l|l|c|c|c}
        $M$ & $N$ & $\Delta_{\mathrm{stand}}(g_B, g_C; g_A)$ & $\Delta_{\mathrm{stand}}(g_A, g_C; g_B)$ & $\Delta_{\mathrm{stand}}(g_A, g_B; g_C)$ \\
        \hline
        1.0 & 1.0   &   0.41429 &    0.00000 &    0.25000 \\
        0.95 & 1.05 &   0.34070 &   -0.03334 &    0.23278 \\
        0.9 & 1.11  &   0.33521 &   -0.02546 &    0.23800 \\
        0.85 & 1.18 &   0.29744 &   -0.03081 &    0.22881 \\
        0.8 & 1.25  &   0.26664 &   -0.03193 &    0.21649 
    \end{tabular}
    \caption{Standard triangular differences for the integral Fr\'echet distance in Eq.~\eqref{integral_frechet} and curves $g_A$, $g_B$, and~$g_C$. These differences quantify the ability of the integral distance to satisfy the standard triangle inequality.}
    \label{tab:experiment_two_standard}
\end{table}

\begin{table}[h!]
    \centering
    \begin{tabular}{l|l|c|c|c}
        $M$ & $N$ & $\mathcal{E}(g_A)$ & $\mathcal{E}(g_B)$ & $\mathcal{E}(g_C)$\\
        \hline
        1.0 & 1.0   &   0.00000 &   0.00000 &    0.00000 \\
        0.95 & 1.05 &   0.02433 &   0.04468 &    0.03616 \\
        0.9 & 1.11  &   0.08462 &   0.07745 &    0.06064 \\
        0.85 & 1.18 &   0.20697 &   0.25687 &    0.13775 \\
        0.8 & 1.25  &   0.36636 &   0.59989 &    0.25338 
    \end{tabular}
    \caption{Offset values for each curve $g_A$, $g_B$, and $g_C$ for the integral Fr\'echet distance in Eq.~\eqref{frechet_type_one}. All offsets were computed over a range of speed limits $M$ and $N$, using  Eq.~\eqref{offset_hybrid}.}
    \label{tab:offset_results_brakatsoulas}
\end{table}

\begin{table}[h!]
    \centering
    \begin{tabular}{l|l|c|c|c}
        $M$ & $N$ & $\mathcal{E}(g_A)$ & $\mathcal{E}(g_B)$ & $\mathcal{E}(g_C)$\\
        \hline
        1.0 & 1.0   &   0.00000 &    0.00000 &    0.00000 \\
        0.95 & 1.05 &   0.12346 &    0.08555 &    0.07685 \\
        0.9 & 1.11  &   0.24191 &    0.17599 &    0.15918 \\
        0.85 & 1.18 &   0.31165 &    0.27835 &    0.24926 \\
        0.8 & 1.25  &   0.44835 &    0.38794 &    0.34474
    \end{tabular}
    \caption{Offset values for each curve $g_A$, $g_B$, and $g_C$, for the integral Fr\'echet distance in Eq.~\eqref{integral_frechet}. All offsets were computed over a range of speed limits $M$ and $N$, using  Eq.~\eqref{offset_simplified}.}
    \label{tab:offset_results}
\end{table}

\begin{table}[h!]
    \centering
    \begin{tabular}{l|l|c|c|c}
        $M$ & $N$ & $\Delta_{\mathrm{hybrid}}(g_B, g_C; g_A)$ & $\Delta_{\mathrm{hybrid}}(g_A, g_C; g_B)$ & $\Delta_{\mathrm{hybrid}}(g_A, g_B; g_C)$ \\
        \hline
        1.0 & 1.0   &   0.58589 &    0.00000 &    0.35355 \\
        0.95 & 1.05 &   0.65085 &    0.09243 &    0.45915 \\
        0.9 & 1.11  &   0.76353 &    0.17805 &    0.55996 \\
        0.85 & 1.18 &   0.94989 &    0.42434 &    0.71584 \\
        0.8 & 1.25  &   1.19301 &    0.84649 &    0.92081 
    \end{tabular}
    \caption{Hybrid triangular differences for the integral Fr\'echet distance (Eq.~\eqref{frechet_type_one}) and curves $g_A$, $g_B$, and~$g_C$. These differences quantify the ability of the integral distance to satisfy the hybrid triangle inequality.}
    \label{tab:experiment_two_offset_brakatsoulas}
\end{table}

\begin{table}[h!]
    \centering
    \begin{tabular}{l|l|c|c|c}
        $M$ & $N$ & $\Delta_{\mathrm{offset}}(g_B, g_C; g_A)$ & $\Delta_{\mathrm{offset}}(g_A, g_C; g_B)$ & $\Delta_{\mathrm{offset}}(g_A, g_B; g_C)$ \\
        \hline
        1.0 & 1.0   &   0.41429 &    0.00000 &    0.25000 \\
        0.95 & 1.05 &   0.46416 &    0.05221 &    0.31000 \\
        0.9 & 1.11  &   0.57712 &    0.15053 &    0.39718 \\
        0.85 & 1.18 &   0.60909 &    0.24754 &    0.47807 \\
        0.8 & 1.25  &   0.71499 &    0.35601 &    0.56123 
    \end{tabular}
    \caption{Offset triangular differences for the integral Fr\'echet distance (Eq.~\eqref{integral_frechet}) and curves $g_A$, $g_B$, and~$g_C$. These differences quantify the ability of the integral distance to satisfy the additive-offset triangle inequality.}
    \label{tab:experiment_two_offset}
\end{table}

\end{document}